\def\ARXIV{}
\newif\ifTQEtemplate
\newif\ifarXiv
\ifdefined\ARXIV\arXivtrue\fi
\let\TeXyear\year % ieeeaccess.cls redefines the \year primitive, which TikZ needs
\ifarXiv
  \TQEtemplatefalse
  \documentclass[11pt,a4paper]{article}
  \usepackage[margin=2.5cm]{geometry}
  \usepackage{lmodern}
  \newcommand{\appendices}{\appendix}
  \newenvironment{IEEEkeywords}{\par\smallskip\noindent\textbf{Keywords:}\ }{\par}
  \date{}
\else
\IfFileExists{ieeeaccess.cls}{%
  \TQEtemplatetrue
  \documentclass{ieeeaccess}
  \let\year\TeXyear
  \AtBeginDocument{\definecolor{accessblue}{cmyk}{1,0.3,0,0.2}}% process equivalent of the class's PANTONE 3015 C spot colour, which TikZ page resources drop
}{%
  \TQEtemplatefalse
  \documentclass[journal]{IEEEtran}
}
\fi

\usepackage{cite}
\usepackage[T1]{fontenc}
\usepackage{amsmath,amssymb,amsfonts,mathtools,bm,amsthm}
\newtheorem{proposition}{Proposition}

\newcommand{\mechInterface}{Interface bottleneck}
\newcommand{\mechOverhead}{Quantum overhead}
\newcommand{\mechScaling}{Unfavorable scaling}
\newcommand{\mechClassical}{Classical competition}

\usepackage{stfloats} 
\usepackage{placeins}
\usepackage{booktabs,tabularx,array,multirow}
\usepackage{graphicx,xcolor,tikz}
\usetikzlibrary{positioning,arrows.meta,calc,fit,shapes.geometric,backgrounds,matrix,decorations.pathreplacing}
\graphicspath{{figures/}{./}}
\usepackage{textcomp,algorithmic,url,microtype}
\usepackage[hidelinks]{hyperref}
\hypersetup{
  pdfsubject={Contract-scoped quantum advantage assessment},
  pdfauthor={Pablo Herrero Gomez, Antonio Jimeno Morenilla, Francisco Pujol-López, Higinio Mora}
}
  
\newcommand{\AuditScientific}{100}
\newcommand{\AuditDocumented}{81}
\newcommand{\AuditVariants}{19}

\newcommand{\AuditTaskFamilies}{6}
\newcommand{\AuditTaskSubfamilies}{23}
\newcommand{\AuditProvenanceGroups}{22}
\newcommand{\AuditPositiveGroups}{21}
\newcommand{\AuditQueryPositive}{25}

\newcommand{\AuditEstablished}{16}

\newcommand{\AuditConditional}{9}
\newcommand{\AuditNamed}{14}
\newcommand{\AuditNegative}{28}
\newcommand{\AuditIndeterminate}{23}
\newcommand{\AuditOutside}{10}
\newcommand{\AuditFavorable}{39}
\newcommand{\AuditCoincidences}{42}
\newcommand{\AuditNotCompared}{13}
\newcommand{\AuditDiscrepancies}{45}
\newcommand{\AuditDiscComparator}{15}
\newcommand{\AuditDiscContract}{11}
\newcommand{\AuditDiscInterface}{12}
\newcommand{\AuditDiscParameter}{7}
\newcommand{\AuditTierRoute}{8}
\newcommand{\AuditTierUniversal}{3}
\newcommand{\AuditTierRestricted}{10}
\newcommand{\AuditTierConditional}{7}
\newcommand{\AuditTierBounded}{13}
\newcommand{\AuditMechShared}{17}
\newcommand{\AuditMechRoute}{4}
\newcommand{\AuditMechClassical}{6}
\newcommand{\AuditMechOverhead}{1}
\newcommand{\AuditNegVariants}{14}
\newcommand{\AuditNegRestricted}{7}

\newcommand{\AuditNegProbes}{21}
\newcommand{\AuditSearchQueryPositive}{8}

\newcommand{\LLMPromptSha}{88cfb727e515}
\newcommand{\LLMSessions}{177}

\newcommand{\LLMZooEntries}{96}
\newcommand{\LLMZooFavourable}{63}
\newcommand{\LLMZooEstablished}{33}

\newcommand{\LLMZooNegative}{12}
\newcommand{\LLMZooIndeterminate}{19}
\newcommand{\LLMZooOutside}{2}
\newcommand{\LLMZooOverlap}{19}
\newcommand{\LLMZooOverlapAgree}{18}

\newcommand{\LLMAuditRecords}{100}
\newcommand{\LLMAgree}{82}
\newcommand{\LLMKappa}{0.77}
\newcommand{\LLMCoarseAgree}{86}
\newcommand{\LLMCoarseKappa}{0.80}

\newcommand{\LLMVarRecords}{19}
\newcommand{\LLMTierAgree}{17}
\newcommand{\LLMBothNegative}{24}

\newcommand{\LLMTypeAgree}{33}
\newcommand{\LLMBothPositive}{33}
\newcommand{\LLMDisagreements}{18}
\newcommand{\LLMDevSessions}{195}
\newcommand{\LLMDevAuditRows}{81}
\newcommand{\LLMDevZooEntries}{85}

\newcommand{\LLMDevZooAlgUsed}{84}
\newcommand{\LLMDevZooUnseen}{11}

\newcommand{\AutoAssessments}{\the\numexpr\LLMAuditRecords+\LLMZooEntries\relax}

\ifarXiv
  \newcommand{\studyarchive}{the Zenodo record~\cite{promptrepo}}
\else
  \newcommand{\studyarchive}{the accompanying archive}
\fi

\newcommand{\fundingnote}{This work was supported by the project Serverless4HPC (Grant PID2023-152804OB-I00), funded by MICIU/AEI/10.13039/501100011033 and by the European Regional Development Fund (ERDF/EU).}

\begin{document}
\title{An End-to-End Cost Model and Evidence Framework for Quantum Advantage} 
\ifTQEtemplate
\history{Date of publication xxxx 00, 0000, date of current version xxxx 00, 0000.}
\doi{10.1109/TQE.2020.DOI}
\author{\uppercase{Pablo Herrero G\'omez}\authorrefmark{1,*},
        \uppercase{Antonio Jimeno Morenilla}\authorrefmark{1},
        \uppercase{Francisco Pujol-L\'opez}\authorrefmark{1}, and
        \uppercase{Higinio Mora}\authorrefmark{1}}
\address[1]{Department of Computer Science Technology and Computation,
            Universidad de Alicante, San Vicente del Raspeig,
            03690 Alicante, Spain}
\corresp{\textsuperscript{*}Corresponding author: Pablo Herrero G\'omez
         (e-mail: pablo.herrero@ua.es).}
\tfootnote{\fundingnote}
\else  
\author{Pablo Herrero G\'omez\textsuperscript{1,*},
        Antonio Jimeno Morenilla\textsuperscript{1},\\
        Francisco Pujol-L\'opez\textsuperscript{1}, and
        Higinio Mora\textsuperscript{1}\\[0.7em]
        {\small\textsuperscript{1}Department of Computer Science Technology and Computation,}\\
        {\small Universidad de Alicante, San Vicente del Raspeig, 03690 Alicante, Spain}\\[0.3em]
        {\small\textsuperscript{*}Corresponding author: \href{mailto:pablo.herrero@ua.es}{pablo.herrero@ua.es}}%
        \thanks{\fundingnote}}
\fi 
\ifTQEtemplate
\markboth{Herrero G\'omez \headeretal: An End-to-End Cost Model and Evidence Framework for Quantum Advantage}%
         {Herrero G\'omez \headeretal: An End-to-End Cost Model and Evidence Framework for Quantum Advantage}
\else
\markboth{Herrero G\'omez et al.: An End-to-End Cost Model and Evidence Framework for Quantum Advantage}%
         {Herrero G\'omez et al.: An End-to-End Cost Model and Evidence Framework for Quantum Advantage}
\fi

\ifTQEtemplate\else\maketitle\fi
\begin{abstract}
A primitive quantum speedup becomes an end-to-end advantage only if it survives the costs of constructing, 
loading, running and reading out the computation, relative to a classical procedure for the same task. End-to-end
analyses have exposed these costs for particular applications, but charging both procedures by the same 
rules and deciding what incomplete bounds support have not been combined in a general procedure. This work derives 
an end-to-end cost model from classical and quantum computational workflows. On a common reference machine, the model 
separates construction, per-run execution and classical postprocessing, charges each at its required frequency, accounts 
for reuse and runs of unequal cost, and applies one formula to both procedures. An assessment framework built 
on this model fixes a comparable task contract, infers speedup bounds from upper and lower cost bounds, assigns 
a scoped verdict with a speedup type or ceiling, diagnoses the limiting mechanism and names the evidence 
missing from undecided comparisons. Two analytical results give task-wide ceilings: an interface ceiling, and 
a transfer of randomized query lower bounds to hybrid procedures whose input reaches the quantum processor only 
through classical reads. A manual audit of \AuditScientific{} algorithm--contract records establishes 
\AuditEstablished{} advantages, all query separations, bounds \AuditNegative{} records by ceilings, and 
finds that the available evidence leaves every end-to-end speedup type undetermined. Written as a frozen 
prompt and applied blind, the rules reproduce \LLMAgree{} of the \LLMAuditRecords{} audited verdicts 
(Cohen's $\kappa=\LLMKappa$) and yield contract-scoped assessments of all entries of the 
Quantum Algorithm Zoo.
\end{abstract}
\ifTQEtemplate 
\begin{keywords}
Computational complexity, end-to-end cost modeling, quantum advantage, quantum algorithms, resource assessment.
\end{keywords}
\titlepgskip=-15pt
\maketitle
\else
\begin{IEEEkeywords}
Computational complexity, end-to-end cost modeling, quantum advantage, quantum algorithms, resource assessment.
\end{IEEEkeywords}
\fi

\section{Introduction}
\label{sec:introduction}

Quantum computing has driven the development of increasingly sophisticated algorithms for problems in optimization, finance, chemistry, materials science, and scientific computing \cite{montanaro2016,dalzell2025book}. Many of these algorithms exhibit remarkable theoretical improvements over classical approaches, including polynomial and, under suitable assumptions, exponential speedups. Establishing advantage for a complete task requires a cost account that connects the algorithmic primitive to input preparation, execution and output, together with a classical procedure that meets the same requirements.

The distinction becomes particularly important when quantum algorithms depend on computational resources that are abstracted away in their original complexity models. Classical data may need to be encoded into quantum states or coherent memory structures; oracle operations may require substantial implementation costs; quantum computations may need to be repeated to achieve a prescribed accuracy; and extracting a classical result may introduce an additional computational burden. The costs of these operations can determine the asymptotic scaling of the complete algorithm, reduce an apparent speedup, or change the conditions under which quantum advantage is achievable. Consequently, the evaluation of quantum algorithms requires a systematic treatment of the computational interfaces connecting input data, quantum processing, and usable outputs.

These costs are widely recognized, and end-to-end analyses trace them for particular algorithms, applications and implementations \cite{aaronson2015fineprint,dalzell2025book,babbush2021focus,tuziemski2026limits}. What these analyses do not provide is a general procedure that charges the classical and quantum procedures by the same rules and states which conclusion a given body of evidence supports. The evidence for a claim usually consists of asymptotic upper bounds for particular algorithms and, more rarely, lower bounds valid for every admissible procedure; whether it certifies an advantage, bounds it or leaves it open depends on the direction and scope of each bound, not only on which costs have been counted.

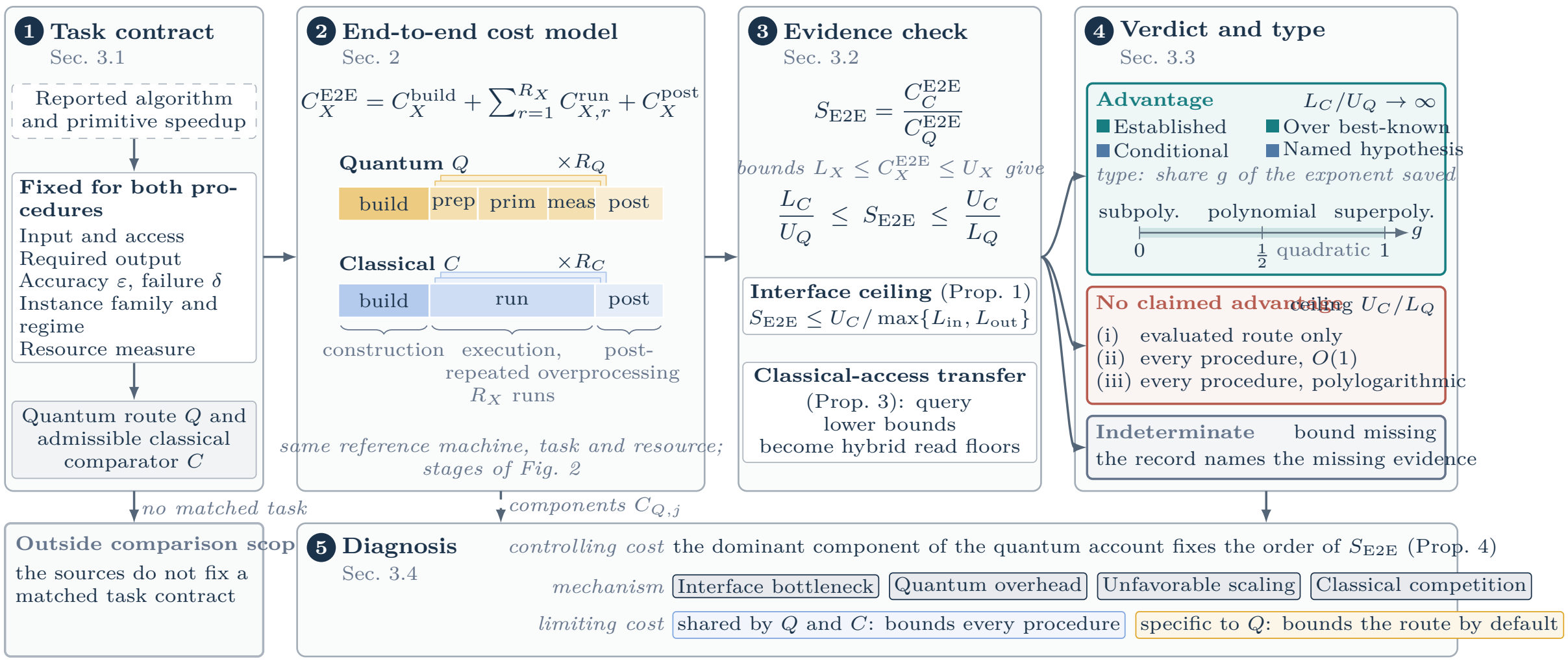
\begin{figure*}[!t]
\centering
\ifarXiv\renewcommand{\scriptsize}{\fontsize{7}{8}\selectfont}\renewcommand{\footnotesize}{\fontsize{8}{9.5}\selectfont}\fi% journal font sizes inside the figure
\resizebox{\ifdim\width>\textwidth\textwidth\else\width\fi}{!}{\begin{tikzpicture}[
  font=\scriptsize, line join=round, >={Latex[length=1.7mm]},
  panel/.style={draw=ovNavy!40, line width=0.6pt, rounded corners=3pt, fill=ovNavy!2},
  stepnum/.style={circle, fill=ovNavy, text=white, font=\scriptsize\bfseries,
    inner sep=0pt, minimum size=3.6mm},
  head/.style={anchor=west, font=\footnotesize\bfseries, text=ovNavy, inner sep=0pt},
  sec/.style={anchor=west, font=\scriptsize, text=ovGray, inner sep=0pt},
  card/.style={draw=ovNavy!35, fill=white, rounded corners=1.5pt, align=center,
    inner sep=2.5pt, text=ovNavy},
  note/.style={text=ovGray, font=\scriptsize\itshape, inner sep=0pt},
  txt/.style={text=ovNavy, inner sep=0pt},
  flow/.style={->, draw=ovNavy!75, line width=0.8pt},
  seg/.style={draw=white, line width=0.6pt, text=ovNavy},
  outcome/.style={draw=#1, line width=0.8pt, fill=#1!7, rounded corners=2pt},
  chip/.style={draw=#1, fill=#1!10, rounded corners=1.2pt, inner sep=1.6pt, text=ovNavy},
  dot/.style={fill=#1, inner sep=0pt, minimum size=1.6mm},
]
\definecolor{ovNavy}{HTML}{1A324A}
\definecolor{ovTeal}{HTML}{177D80}
\definecolor{ovBlue}{HTML}{5079A5}
\definecolor{ovCoral}{HTML}{B65B4E}
\definecolor{ovGray}{HTML}{64748B}
\definecolor{ovLight}{HTML}{ABB4BE}
\definecolor{ovQ}{HTML}{E0A526}
\definecolor{ovC}{HTML}{7EA6E0}
\def\ovbot{-6.0}\def\ovrowtop{-6.4}\def\ovrowbot{-8.05}
\def\ovAx{0}\def\ovAw{3.2}
\def\ovBx{3.62}\def\ovBw{5.05}
\def\ovCx{9.09}\def\ovCw{3.75}
\def\ovDx{13.26}\def\ovDw{4.74}
\def\ovflow{-3.1}
\pgfmathsetmacro\ovAc{\ovAx+\ovAw/2}
\pgfmathsetmacro\ovBc{\ovBx+\ovBw/2}
\pgfmathsetmacro\ovCc{\ovCx+\ovCw/2}
\pgfmathsetmacro\ovDc{\ovDx+\ovDw/2}

\foreach \x/\w/\n/\t/\s in {
  \ovAx/\ovAw/1/Task contract/Sec.~\ref{subsec:comparable-tasks},
  \ovBx/\ovBw/2/End-to-end cost model/Sec.~\ref{sec:cost-model},
  \ovCx/\ovCw/3/Evidence check/Sec.~\ref{subsec:comparison-bounds},
  \ovDx/\ovDw/4/Verdict and type/Sec.~\ref{subsec:advantage-characterization}}{
  \draw[panel] (\x,0) rectangle ++(\w,\ovbot);
  \node[stepnum] at (\x+0.3,-0.3) {\n};
  \node[head] at (\x+0.55,-0.3) {\t};
  \node[sec] at (\x+0.55,-0.62) {\s};
}

\node[card, dashed, text width=2.85cm, anchor=north] (alg) at (\ovAc,-0.95)
  {Reported algorithm\\and primitive speedup};
\node[card, text width=2.85cm, anchor=north, align=left] (fields) at (\ovAc,-2.05)
  {\textbf{Fixed for both procedures}\\[1pt]
   Input and access\\
   Required output\\
   Accuracy $\varepsilon$, failure $\delta$\\
   Instance family and regime\\
   Resource measure};
\node[card, text width=2.85cm, anchor=south, fill=ovNavy!6] (matched) at (\ovAc,\ovbot+0.15)
  {Quantum route $Q$ and\\admissible classical\\comparator $C$};
\draw[flow] (alg) -- (fields);
\draw[flow] (fields) -- (matched);

\node[anchor=north, font=\footnotesize, txt] at (\ovBc,-0.95)
  {$C_X^{\mathrm{E2E}}=C_X^{\mathrm{build}}
    +\sum_{r=1}^{R_X}C_{X,r}^{\mathrm{run}}+C_X^{\mathrm{post}}$};
\pgfmathsetmacro\ovbl{\ovBx+0.51}
\pgfmathsetmacro\ovbb{\ovbl+1.13}
\pgfmathsetmacro\ovrp{\ovbb+0.6}
\pgfmathsetmacro\ovrq{\ovrp+0.87}
\pgfmathsetmacro\ovre{\ovrq+0.58}
\pgfmathsetmacro\ovpe{\ovre+0.85}
\pgfmathsetmacro\ovrw{\ovre-\ovbb}
\def\ovh{0.42}
\foreach \Y/\col/\who/\R in {-2.65/ovQ/{\textbf{Quantum} $Q$}/R_Q, -3.85/ovC/{\textbf{Classical} $C$}/R_C}{
  \foreach \k in {2,1}{
    \draw[fill=\col!16, draw=\col!65] (\ovbb+0.07*\k,\Y+0.07*\k) rectangle ++(\ovrw,\ovh);}
  \node[anchor=south west, txt] at (\ovbl,\Y+\ovh+0.16) {\who};
  \node[anchor=south east, txt] at (\ovre+0.16,\Y+\ovh+0.16) {$\times\R$};
  \draw[seg, fill=\col!58] (\ovbl,\Y) rectangle node{build} (\ovbb,\Y+\ovh);
  \draw[seg, fill=\col!20] (\ovre,\Y) rectangle node{post} (\ovpe,\Y+\ovh);
}
\draw[seg, fill=ovQ!36] (\ovbb,-2.65) rectangle node{prep} (\ovrp,-2.65+\ovh);
\draw[seg, fill=ovQ!36] (\ovrp,-2.65) rectangle node{prim} (\ovrq,-2.65+\ovh);
\draw[seg, fill=ovQ!36] (\ovrq,-2.65) rectangle node{meas} (\ovre,-2.65+\ovh);
\draw[seg, fill=ovC!38] (\ovbb,-3.85) rectangle node{run} (\ovre,-3.85+\ovh);
\begin{scope}[decoration={brace, mirror, amplitude=3pt}, draw=ovGray, text=ovGray]
  \draw[decorate] (\ovbl+0.03,-3.95) -- node[below=2.5pt, align=center]{construction} (\ovbb-0.03,-3.95);
  \draw[decorate] (\ovbb+0.03,-3.95) -- node[below=2.5pt, align=center]{execution,\\repeated over\\$R_X$ runs} (\ovre-0.03,-3.95);
  \draw[decorate] (\ovre+0.03,-3.95) -- node[below=2.5pt, align=center]{post-\\processing} (\ovpe-0.03,-3.95);
\end{scope}
\node[anchor=south, note, align=center] at (\ovBc,\ovbot+0.15)
  {same reference machine, task and resource;\\stages of Fig.~\ref{fig:workflows}};

\node[anchor=north, font=\footnotesize, txt] at (\ovCc,-0.9)
  {$S_{\mathrm{E2E}}=\dfrac{C_C^{\mathrm{E2E}}}{C_Q^{\mathrm{E2E}}}$};
\node[anchor=north, note] at (\ovCc,-1.84) {bounds $L_X\le C_X^{\mathrm{E2E}}\le U_X$ give};
\node[anchor=north, font=\footnotesize, txt] at (\ovCc,-2.27)
  {$\dfrac{L_C}{U_Q}\;\le\;S_{\mathrm{E2E}}\;\le\;\dfrac{U_C}{L_Q}$};
\node[card, text width=3.5cm, inner sep=2pt, anchor=north] at (\ovCc,-3.35)
  {\textbf{Interface ceiling} (Prop.~\ref{prop:interface-ceiling})\\[1pt]
   \mbox{$S_{\mathrm{E2E}}\le U_C/\max\{L_{\mathrm{in}},L_{\mathrm{out}}\}$}};
\node[card, text width=3.5cm, inner sep=2pt, anchor=north] at (\ovCc,-4.4)
  {\textbf{Classical-access transfer}\\[1pt]
   (Prop.~\ref{prop:classical-transfer}): query lower bounds\\become hybrid read floors};

\pgfmathsetmacro\ovox{\ovDx+0.15}
\def\ovow{4.44}
\pgfmathsetmacro\ovor{\ovox+\ovow}
\draw[outcome=ovTeal] (\ovox,-0.95) rectangle (\ovor,-3.32);
\node[anchor=north west, txt, text=ovTeal, font=\scriptsize\bfseries] at (\ovox+0.1,-1.05) {Advantage};
\node[anchor=north east, txt] at (\ovor-0.1,-1.05) {$L_C/U_Q\to\infty$};
\foreach \dx/\dy/\col/\lab in {0/-1.48/ovTeal/Established, 2.1/-1.48/ovTeal/Over best-known,
                               0/-1.78/ovBlue/Conditional, 2.1/-1.78/ovBlue/Named hypothesis}{
  \node[dot=\col] at (\ovox+0.2+\dx,\dy) {};
  \node[anchor=west, txt] at (\ovox+0.32+\dx,\dy) {\lab};}
\node[anchor=north west, note] at (\ovox+0.1,-1.98) {type: share $g$ of the exponent saved};
\pgfmathsetmacro\ovgl{\ovox+0.65}
\pgfmathsetmacro\ovgr{\ovor-0.75}
\pgfmathsetmacro\ovgm{(\ovgl+\ovgr)/2}
\fill[ovTeal!22] (\ovgl,-2.86) rectangle (\ovgr,-2.74);
\draw[->, draw=ovNavy!70, line width=0.6pt] (\ovgl,-2.8) -- (\ovgr+0.3,-2.8)
  node[right=0.5pt, txt]{$g$};
\foreach \gx/\num/\reg in {\ovgl/0/subpoly., \ovgm/\tfrac12/polynomial, \ovgr/1/superpoly.}{
  \draw[ovNavy!70] (\gx,-2.88) -- (\gx,-2.72);
  \node[anchor=south, txt, inner sep=1.5pt] at (\gx,-2.72) {\reg};
  \node[anchor=north, txt, inner sep=1.5pt] at (\gx,-2.88) {$\num$};}
\node[anchor=north west, txt, text=ovGray, inner sep=1.5pt] at (\ovgm+0.12,-2.86) {quadratic};
\draw[outcome=ovCoral] (\ovox,-3.47) rectangle (\ovor,-4.92);
\node[anchor=north west, txt, text=ovCoral, font=\scriptsize\bfseries] at (\ovox+0.1,-3.57) {No claimed advantage};
\node[anchor=north east, txt] at (\ovor-0.1,-3.57) {ceiling $U_C/L_Q$};
\node[anchor=north west, txt, align=left] at (\ovox+0.1,-3.96)
  {(i)\hphantom{ii} evaluated route only\\
   (ii)\hphantom{i} every procedure, $O(1)$\\
   (iii) every procedure, polylogarithmic};
\draw[outcome=ovGray] (\ovox,-5.07) rectangle (\ovor,-5.85);
\node[anchor=north west, txt, text=ovGray, font=\scriptsize\bfseries] at (\ovox+0.1,-5.17) {Indeterminate};
\node[anchor=north east, txt] at (\ovor-0.1,-5.17) {bound missing};
\node[anchor=north west, txt] at (\ovox+0.1,-5.5) {the record names the missing evidence};

\draw[flow] (\ovAx+\ovAw,\ovflow) -- (\ovBx,\ovflow);
\draw[flow] (\ovBx+\ovBw,\ovflow) -- (\ovCx,\ovflow);
\foreach \y in {-2.1,-4.2,-5.46}{
  \draw[flow] (\ovCx+\ovCw,\ovflow) .. controls (\ovCx+\ovCw+0.22,\ovflow) and (\ovox-0.25,\y) .. (\ovox,\y);}

\draw[outcome=ovLight] (\ovAx,\ovrowtop) rectangle (\ovAx+\ovAw,\ovrowbot);
\node[anchor=north west, txt, text=ovGray, font=\scriptsize\bfseries] at (\ovAx+0.12,\ovrowtop-0.15) {Outside comparison scope};
\node[anchor=north west, txt, align=left] at (\ovAx+0.12,\ovrowtop-0.52)
  {the sources do not fix a\\matched task contract};
\draw[flow] (\ovAc,\ovbot) -- node[right=2pt, note]{no matched task} (\ovAc,\ovrowtop);
\draw[panel] (\ovBx,\ovrowtop) rectangle (\ovDx+\ovDw,\ovrowbot);
\node[stepnum] at (\ovBx+0.3,\ovrowtop-0.3) {5};
\node[head] at (\ovBx+0.55,\ovrowtop-0.3) {Diagnosis};
\node[sec] at (\ovBx+0.55,\ovrowtop-0.62) {Sec.~\ref{subsec:bottleneck-failure-analysis}};
\pgfmathsetmacro\ovml{\ovBx+4.65}
\node[anchor=east, note] at (\ovml-0.1,\ovrowtop-0.3) {controlling cost};
\node[anchor=west, txt] at (\ovml,\ovrowtop-0.3)
  {the dominant component of the quantum account fixes the order of $S_{\mathrm{E2E}}$ (Prop.~\ref{prop:dominant-component})};
\node[anchor=east, note] at (\ovml-0.1,\ovrowtop-0.78) {mechanism};
\node[chip=ovNavy, anchor=west] (m1) at (\ovml,\ovrowtop-0.78) {\mechInterface};
\node[chip=ovNavy, anchor=west] (m2) at ([xshift=1.2mm]m1.east) {\mechOverhead};
\node[chip=ovNavy, anchor=west] (m3) at ([xshift=1.2mm]m2.east) {\mechScaling};
\node[chip=ovNavy, anchor=west] (m4) at ([xshift=1.2mm]m3.east) {\mechClassical};
\node[anchor=east, note] at (\ovml-0.1,\ovrowtop-1.26) {limiting cost};
\node[chip=ovC, anchor=west] (s1) at (\ovml,\ovrowtop-1.26) {shared by $Q$ and $C$: bounds every procedure};
\node[chip=ovQ, anchor=west] (s2) at ([xshift=1.2mm]s1.east) {specific to $Q$: bounds the route by default};
\draw[flow] (\ovDc,\ovbot) -- (\ovDc,\ovrowtop);
\draw[flow, dashed] (\ovBc,\ovbot) -- node[right=2pt, note]{components $C_{Q,j}$} (\ovBc,\ovrowtop);
\end{tikzpicture}}% scaled only if wider than the text block
\caption{Overview of the end-to-end assessment of a quantum algorithm; each stage names the section that develops it, and Section~\ref{sec:results} applies all five to the audited records. (1)~A task contract fixes the input and access, output, accuracy, reliability, instance family and resource for the quantum route $Q$ and an admissible classical comparator $C$; without a matched contract, the record lies outside comparison scope. (2)~The cost model charges construction, every execution run and classical postprocessing to both procedures. (3)~Lower and upper bounds on the two costs bound the end-to-end speedup $S_{\mathrm{E2E}}$; the interface ceiling and the classical-access transfer give ceilings valid for every procedure with the declared interface. (4)~The available bounds determine the verdict and, for an advantage, its type through the exponent $g$; a negative verdict records the scope of its speedup ceiling. (5)~The diagnosis identifies the controlling cost, its mechanism and whether it is shared by both procedures.}
\label{fig:assessment-overview}
\end{figure*}

This work addresses both requirements. It derives an end-to-end cost model from the classical and quantum computational workflows, on a common reference machine and with one formula for both procedures, and builds on it an assessment framework that turns upper and lower bounds on the two costs into a scoped verdict, a speedup type or ceiling, and a diagnosis of the limiting cost. Fig.~\ref{fig:assessment-overview} shows how these stages combine.

Case identifiers have the form \texttt{Axx-y}, where \texttt{Axx} identifies the algorithm entry and \texttt{y} distinguishes its recorded task contracts. The paired element-distinctness records illustrate a concrete decision produced by the procedure: coherent value access supports an established query-model advantage (A60-1), while controller-mediated explicit input gives a bounded end-to-end speedup ceiling (A60-2). The assessment identifies the access contract and its read lower bound as the reason for the change. Section~\ref{subsec:results-contract-pairs} develops this example alongside the effect of changing a Hamiltonian-simulation output from a scalar observable to a full classical state vector.

The authors applied the framework manually to \AuditScientific{} algorithm--contract records across \AuditTaskFamilies{} task families. Its rules, written as a frozen prompt for a language-model agent, were then applied blind to the same records and to the \LLMZooEntries{} entries of the Quantum Algorithm Zoo, a public catalogue of quantum speedups \cite{zoo}. These \AuditScientific{} manual and \AutoAssessments{} automated assessments share algorithms and sources, so they are not independent observations. They show that one procedure applies across task families and interfaces and that its rules can be reproduced without access to the authors' decisions. In the audit no record has a certified end-to-end type; this is a conclusion about the published evidence, and for each record the framework names the bound that is missing.

For quantum engineering, the same decomposition identifies which part of a complete computation decides whether an algorithmic speedup survives: data access, construction, readout, implementation overhead or a competing classical method. It therefore states what an interface, an architecture or an implementation must provide for an algorithmic advantage to carry over to a complete computation.

\subsection*{Related Work}

Prior work provides four elements that the present assessment combines: the identification of the costs left implicit by primitive speedups, end-to-end cost and runtime accounts, criteria for evaluating advantage claims, and the dependence of comparisons on the access model.

\paragraph*{Costs left implicit by primitive speedups} The speedups of quantum linear-algebra algorithms depend on input loading, state preparation, readout and conditioning, which their complexity statements leave implicit \cite{aaronson2015fineprint}. End-to-end complexity extends the account to the full problem of interest, including classical pre- and postprocessing and the instantiation of oracles and data-access structures, and traces it to the underlying primitives and classical competitors \cite{dalzell2025book}. Complete resource analyses of individual applications show that this accounting can change an assessment \cite{dalzell2023qipm,berry2024tda}.

\paragraph*{End-to-end cost and runtime accounts} Speedup has been defined as the ratio of classical to quantum cost, with wall-clock times that include setup and readout, and speedup over a selected algorithm has been distinguished from speedup over the best available one \cite{ronnow2014speedup}. Runtime comparisons through per-step costs and break-even sizes show that error-correction overheads, hardware speed and data bandwidth can prevent small polynomial speedups from paying off at practical sizes \cite{babbush2021focus,hoefler2023hype,choi2023tortoise}. Measured execution time has been decomposed into compilation, classical processing and quantum execution \cite{lubinski2023benchmarks,wack2021clops}, benchmarking methodologies have been reviewed \cite{proctor2025benchmarking,chatterjee2025crossmodel}, runtimes and classical baselines have been derived from experiments \cite{tuziemski2026limits}, and hybrid runtimes have been split into quantum computation, classical computation and communication \cite{rao2026performance}. Charging every quantum gate as an operation of a classical word-RAM controller gives classical and quantum procedures a common unit, with hardware construction outside the model \cite{jaques2019ram}. The cost of a noisy quantum--classical workflow has been written as a one-time setup, repeated state preparation, execution and readout, and classical recovery and postprocessing, with the same cost model required for the classical workflow and an advantage ratio defined against the best available classical method under matched requirements \cite{du2026recoverable}. That account, the closest in form to the present one, serves to separate the recoverability of information under noise from computational advantage: its repetitions have equal cost, the classical side enters as a single cost, and the ratio is evaluated numerically.

\paragraph*{Criteria for advantage claims} Advantage has been defined operationally through the validation of experimental outputs \cite{lanes2025framework}, characterized by predictability, typicality, robustness, verifiability and usefulness \cite{huang2025vast}, and placed within stages of application development from abstract algorithm to deployment \cite{babbush2026grand}. The quantum mechanisms that produce an advantage have been classified, with the evidence for the classical comparison graded separately and the classification applied to fifty published claims \cite{pere2026kind}. For quantum machine learning, the cost of classical-data encodings has been examined and a checklist for input-dependent claims proposed \cite{faryad2026input}.

\paragraph*{Access models} Quantum random-access memory has long been studied as a mechanism for coherent data access \cite{giovannetti2008qram}, and its resource requirements and architectural assumptions have been examined critically \cite{jaques2025}. Quantum-inspired classical algorithms have strengthened the comparators for data-intensive tasks \cite{tang2019,chia2022}, showing how access assumptions alter the relative performance of quantum and classical approaches.

\paragraph*{Position of this work} The present work shares with these precedents the decomposition of a workflow into setup, repetitions and postprocessing, a common machine for classical and quantum operations, a symmetric speedup ratio and graded evidence for the classical comparison. It differs in three respects, each of which adds a capability to the assessment. First, the cost account is used through bounds rather than evaluated. Runtime models and advantage ratios quantify a given implementation or cost model \cite{babbush2021focus,rao2026performance,du2026recoverable}; here both costs are written term by term on one machine, with explicit boundaries, runs of unequal cost and reuse, so that a lower bound on any term bounds the whole cost. Lower bounds on access and output terms alone then give ceilings valid for every procedure with a declared interface (Propositions~\ref{prop:interface-ceiling} and~\ref{prop:classical-transfer}), which the account of one implementation cannot give. Second, explicit rules state what one-sided asymptotic bounds support: whether they certify, cap or leave open the speedup; whether the conclusion holds against one classical method, the best-known one or every admissible procedure; and the speedup type, through a relative exponent, or the ceiling and its scope. Existing criteria grade claims without deriving these conclusions from costs \cite{lanes2025framework,huang2025vast,pere2026kind}. Third, the limiting mechanism is identified with the dominant term of the cost account (Proposition~\ref{prop:dominant-component}) and recorded as shared by both procedures or specific to the quantum route. This separates an interface that limits every procedure from an overhead that a better quantum implementation could remove, whereas existing taxonomies classify the mechanism that produces an advantage \cite{pere2026kind}. Together, these let one set of rules certify, bound or leave open claims across task families and access models, and name for each open comparison the bound that would decide it.

\paragraph*{Relation to earlier work} An earlier study by the authors \cite{herrero2026e2e} introduced claims with declared input-access and output contracts, wrote the quantum end-to-end cost as repetitions times the cost of one access, primitive and measurement cycle, compared it with the best interface-admissible classical baseline, and audited quantum topological data analysis with a transcript-level admissibility relation. The present work reuses its contract notion, its distinction between compact and dense outputs and its per-cycle decomposition of a quantum run. It generalizes the cost account into the symmetric model of Section~\ref{sec:cost-model} and the contract into the seven fields of Table~\ref{tab:comparison-contract}, and adds the evidence-to-claim rules, the verdict taxonomy with its scope levels, the relative exponent, the mechanism diagnosis, the propositions and the cross-family application; the admissibility relation is not used.

\subsection*{Contributions}

The contributions of this work are as follows.
\begin{enumerate}
    \item \textbf{An end-to-end cost model derived from computational workflows} (Section~\ref{sec:cost-model}). The model fixes a reference machine and compatible cost units for both procedures, delimits what the account includes, separates construction, per-run execution and postprocessing with their execution frequencies, accounts for reuse and for runs of unequal cost, and writes the classical and quantum costs in one formula. In the assessment, it determines what any cost bound must cover.

    \item \textbf{An assessment framework built on this model} (Section~\ref{sec:advantage-framework}). Task contracts make the two procedures comparable. An evidence-to-claim matrix turns upper and lower bounds on the two costs into bounds on the speedup. Decision rules assign a verdict with its comparator scope, and either a speedup type, measured by a relative exponent, or a ceiling with its scope. A component-level diagnosis identifies the limiting mechanism, whether both procedures share it, and the evidence needed to resolve an indeterminate comparison. The same evidence therefore leads to the same verdict, and each verdict names what would change it.

    \item \textbf{Analytical results connecting interfaces to task-wide conclusions} (Section~\ref{sec:advantage-framework} and Appendix~\ref{app:cost-scaling-proofs}). An interface ceiling combines input and output lower bounds with a classical upper bound. A classical-access transfer extends randomized query lower bounds to hybrid procedures whose input reaches the coprocessor only through controller reads. A dominant-component proposition justifies diagnosing a speedup from its controlling cost, and a gate-set and topology proposition states when the speedup type is unaffected by compilation choices.

    \item \textbf{Application and operationalization of the framework} (Section~\ref{sec:results}). A manual audit of \AuditScientific{} records against their primary sources gives a verdict, type or ceiling, and mechanism for each, and shows how access and output contracts change the conclusion supported by a primitive speedup. Written as a frozen prompt and applied blind to the same records, the rules reproduce \LLMAgree{} of the \LLMAuditRecords{} verdicts (Cohen's $\kappa=\LLMKappa$) and the speedup type in all \LLMBothPositive{} records with the same favorable verdict. Applied to the \LLMZooEntries{} entries of the Quantum Algorithm Zoo, they give a contract-scoped census of a public catalogue.
\end{enumerate}

\section{An End-to-End Computational Cost Model}
\label{sec:cost-model}

An end-to-end assessment relates the computational process required to solve a problem to the cost of an admissible classical solution. Classical and quantum procedures may start from different representations of the same input, rely on different operations, and require different steps to produce the requested output. These steps must be identified before their costs can be compared. The cost model extends the end-to-end accounting of an earlier study \cite{herrero2026e2e} into one formula applied to both procedures. It organizes each procedure around two activities, preparing the computation for execution and carrying out the operations needed to obtain its result, derives their costs from the classical and quantum workflows, and forms stage~2 of the assessment in Fig.~\ref{fig:assessment-overview}; every later stage is stated in terms of it.

\subsection{Computational Models and Workflows}
\label{subsec:computational-models-workflows}

\begin{figure*}[!t]
    \centering
    \includegraphics[width=0.75\textwidth]{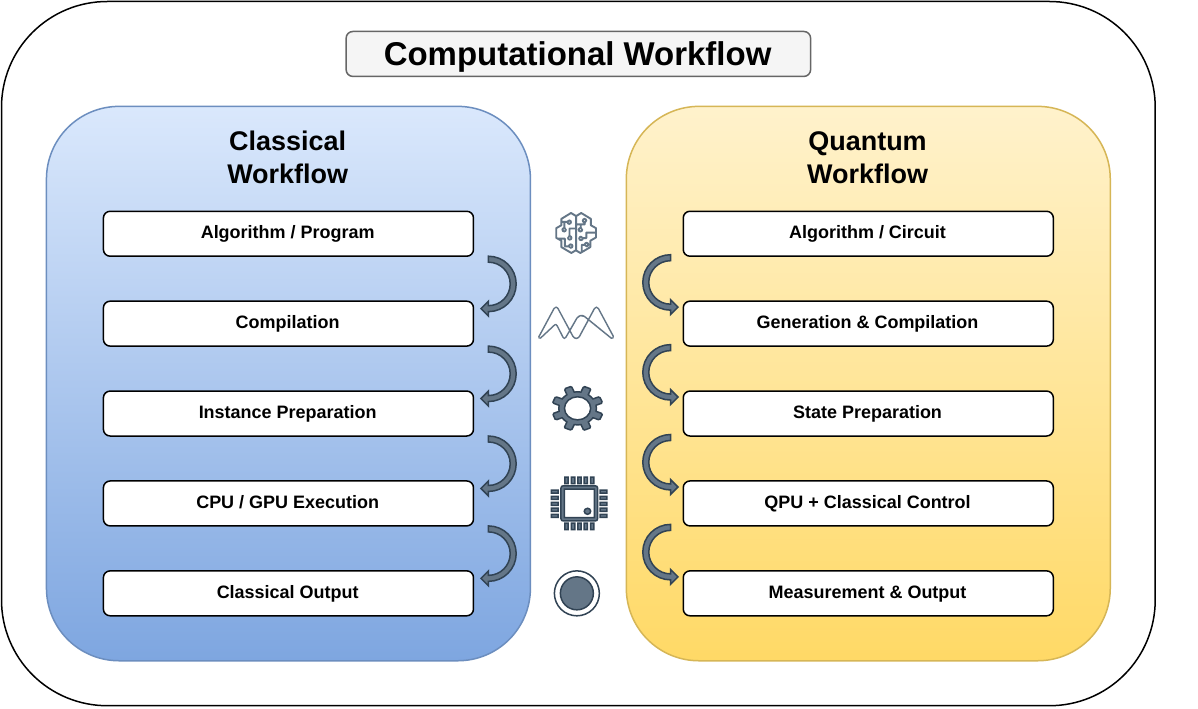}
    \caption{Classical and quantum computational workflows, from a program or circuit description to the requested output.}
    \label{fig:workflows}
\end{figure*}

In conventional algorithm analysis, classical computation is expressed as a sequence of elementary instructions executed by an abstract machine; the number of instructions, together with the cost assigned to each, determines how execution scales with the input size. This specification is the \emph{Algorithm / Program} block that opens the classical workflow in Fig.~\ref{fig:workflows}.

Quantum computation is modeled using the gate-based circuit model \cite{bernstein1997complexity,montanaro2016,dalzell2025book}. A circuit acts on a register of qubits through gates and measurements: its width is the number of qubits, its gate count the number of operations, and its depth the number of sequential layers under an assumed parallelism model. A physical-time account additionally specifies operation durations and scheduling. A quantum algorithm is specified as a family of circuits whose width, gate count, and depth depend on a problem-size parameter $N$, and it may apply subroutines such as oracles repeatedly within one execution. This family is the corresponding \emph{Algorithm / Circuit} block of the quantum workflow. Query complexity counts applications of a designated oracle, whereas gate complexity counts the operations needed to implement the computation at the declared gate level; the two coincide only under additional assumptions about oracle implementation.

A classical program ordinarily generates the circuit description, synthesizes its subroutines, and compiles the result for the target device, a step shown as the quantum \emph{Generation \& Compilation} block in Fig.~\ref{fig:workflows}. This processing is classical computational work, separate from applying the compiled operations on quantum hardware under classical control in the \emph{QPU + Classical Control} block \cite{shende2006synthesis,nation2025benchpress}. In the figure, construction includes the instance-dependent work in the classical \emph{Compilation} and \emph{Instance Preparation} blocks or the quantum \emph{Generation \& Compilation} block. Quantum execution begins with \emph{State Preparation} and continues through \emph{QPU + Classical Control} and \emph{Measurement \& Output}. Its classical counterpart is \emph{CPU / GPU Execution}. The figure shows a single pass through the quantum execution blocks, whereas a hybrid workflow may execute a circuit repeatedly, change measurement settings, alternate circuit executions with classical calculations, or use mid-circuit measurements to select later operations. Languages such as OpenQASM~3 express these hybrid programs within the circuit model \cite{cross2022openqasm3}.
 
The logical circuit may assume that any two qubits can interact, whereas a hardware device has a fixed connectivity, and operations between distant qubits require additional gates to bring them together. These routing gates are inserted in the \emph{Generation \& Compilation} block of Fig.~\ref{fig:workflows} and executed in \emph{QPU + Classical Control}. This difference matters asymptotically only when the circuit width grows with the problem size, as in quantum memories, basis encodings of explicit data, or search over a physically distributed memory. Aaronson and Ambainis analyzed search over spatial regions, in which moving between memory locations costs time proportional to their distance: a direct implementation of Grover's algorithm on a two-dimensional grid loses its speedup, and an almost quadratic speedup is recovered by algorithms designed for that geometry \cite{aaronson2005spatial}. Proposition~\ref{prop:gate-set-topology} in Appendix~\ref{app:cost-scaling-proofs} states when the topology can be left undeclared.

Both procedures are expressed on the same reference machine, on which every operation of both workflows in Fig.~\ref{fig:workflows} is charged: a classical word-RAM that can send gates and measurements to a quantum coprocessor and receive the measurement outcomes. The machine is the quantum random-access machine of Knill \cite{knill1996pseudocode}, with the per-operation charging that Jaques and Schanck used to express classical and quantum cryptanalytic algorithms in a common unit \cite{jaques2019ram}; here it serves as the accounting machine for both procedures of any task, including construction and postprocessing, which that cryptanalytic model leaves out. The coprocessor receives input-dependent information through operations issued by the classical controller. The classical comparator is the same machine with the coprocessor disabled. The elementary cost units are classical instructions on words of $O(\log N)$ bits and logical gates or measurements acting on $O(1)$ qubits, with gates taken from a declared universal set; each counts as one operation.
An oracle call is charged at the cost of its implementation on this machine. A source-level query bound is recorded in its declared oracle model; a logical-work account charges the gates and classical operations implementing each call.

Both classical and quantum cost accounts include preparing an executable procedure and running it. What differs is the work required to prepare that executable form, the operations performed during execution, and the frequency with which each activity must be repeated. These observations motivate the separation of \emph{construction cost} and \emph{execution cost} developed in the following subsection.

\subsection{Construction and Execution Costs}
\label{subsec:construction-execution-costs}

The workflows of Fig.~\ref{fig:workflows} involve two distinct forms of computational work. Before a procedure can be run, its required instructions and reusable resources must be prepared; once they are available, those instructions must be carried out to obtain the requested result. These activities are termed \emph{construction} and \emph{execution}. This distinction applies to both classical and quantum computing, but the operations involved, and the opportunities to reuse their results, depend on the implementation. The decomposition assigns circuit generation and gate execution their respective costs in the complete task.

\emph{Construction cost} covers the computations needed to prepare an executable procedure or a resource that will be used by it. For a quantum algorithm, this includes generating the circuits for data encoding, algorithmic subroutines, and measurement configurations, and compiling them for a target device, which is the work of the \emph{Generation \& Compilation} block. Hardware compilation, which translates gates into a native set, assigns logical to physical qubits, and schedules operations, is carried out by classical software whose cost depends on the procedures employed \cite{shende2006synthesis,nation2025benchpress}. The construction steps that most often decide the asymptotic comparison, however, are those driven by the data: building the structure through which the circuit accesses the input, computing the parameters of a state-loading circuit from explicitly supplied data, which requires reading all $N$ items, and synthesizing an oracle from a data set \cite{plesch2011stateprep,jaques2025}. The construction of a reusable access structure is likewise different from the cost of accessing it during computation \cite{giovannetti2008qram,jaques2025}.

Construction is charged when the task requires generation or preparation. A supplied compiled circuit or classical executable sets the starting boundary after the corresponding compilation block in Fig.~\ref{fig:workflows}; changes to input data, circuit structure, measurement settings or target device incur the associated generation and compilation work. Instance-dependent preprocessing and data structures follow this rule on both processors. The account measures computational operations required by the task.

Compilation and construction therefore enter the account in three ways. (i)~\emph{Instance-independent compilation}, which produces a circuit usable for every instance of a given size, lies outside the per-instance account on both sides, at the same boundary as an already compiled classical executable; it is reported separately as an up-front cost. (ii)~\emph{Instance-dependent compilation} by a compiler whose cost is nearly linear in the circuit size, applied to a circuit of polylogarithmic width, costs $O(G\,\mathrm{polylog}\,G)$ for a circuit of $G$ gates. It is absorbed by the execution cost, which is already $\Omega(G)$, and leaves a polynomial or superpolynomial advantage type unchanged, by the argument of Proposition~\ref{prop:gate-set-topology}. The exceptions must be declared: synthesis of arbitrary unitaries, whose cost is exponential in the number of qubits \cite{shende2006synthesis}; routing optimizers whose runtime must be charged when used; and procedures that regenerate the circuit at every iteration.
(iii)~\emph{Data-dependent construction}, such as state-loading parameters, memory initialization or oracle synthesis, contributes according to the data size and the declared interface (Proposition~\ref{prop:explicit-data}). Instance-independent compilation has the same accounting boundary for both processors; generating an instance-dependent instruction list costs at least its description length.

\emph{Execution cost} comprises the operations performed to produce the required output once the relevant instructions and resources are available. For a quantum procedure, these operations can be organized into three computational functions, which follow the quantum execution blocks of Fig.~\ref{fig:workflows}:
\begin{enumerate}
    \item \textbf{Data loading} (\emph{State Preparation}): initializing the register, preparing the required quantum states, and accessing the input data. Its cost is the work performed by the chosen encoding and state-preparation operations. A direct active-circuit lookup for an arbitrary $N$-word table can use $O(N)$ word-controlled operations, with additional dependence on word size; this gives a concrete active-lookup implementation baseline. Structured functions and passive memory receive the access costs of their declared implementations or architecture assumptions \cite{jaques2025}.
    \item \textbf{Quantum processing} (\emph{QPU + Classical Control}): applying the gates and subroutines that implement the algorithm. Oracle calls contribute through both their number of applications and the cost of implementing each call; the logical account charges the gates implementing each query.
    \item \textbf{Data extraction} (\emph{Measurement \& Output}): performing the measurements, additional operations, and reconstruction needed by the requested output. A decision bit, an expectation value, samples, and an explicit classical description can require different resources \cite{dalzell2025book,huggins2022multiple}. The number of repetitions required for a given precision depends on whether the procedure can estimate coherently (Sec.~\ref{subsec:problem-size-scaling}).
\end{enumerate}
The figure draws these functions as consecutive blocks, but they also identify execution costs across interleaved operations. Data re-uploading can interleave loading and processing, and dynamic circuits can interleave measurements with classically controlled operations \cite{cross2022openqasm3}. Each operation has one charge: gates implementing an oracle are included in its cost, and the surrounding circuit contributes its additional gates.

Execution also includes repeated circuit runs and the classical work performed between or after them. Repeating a subroutine coherently within one circuit is different from running the entire circuit for multiple shots. Hybrid procedures can alternate quantum evaluations with classical parameter updates, and a compiled circuit structure may remain reusable while its parameters change \cite{peruzzo2014vqe}. Classical control, sample aggregation and postprocessing are charged at their actual execution frequency, including aggregation after a collection of shots. Thus, both construction and execution can occur more than once, with their execution frequencies recorded separately.

Reuse determines the number of construction charges within the task. A circuit compiled once contributes its size-dependent compilation cost once \cite{dalvi2024onetime}. Reusing the compiled circuit avoids repeating the \emph{Generation \& Compilation} block of Fig.~\ref{fig:workflows}, while the state preparation, gates, oracle applications, and measurements required by successive executions remain chargeable. This separation also accommodates algorithms that generate new circuit configurations during their operation within the same task.

To evaluate either cost quantitatively, the operations must next be related to the parameters of the computational problem. Precision, success probability, conditioning and the required output can each change the circuit, the number of executions or both. The unified cost model therefore specifies the problem parameters and their scaling before combining construction and execution costs.

\subsection{Problem Size and Cost Scaling}
\label{subsec:problem-size-scaling}

\subsubsection*{Choice of problem size}

The first question in a cost comparison is what grows when the problem gets larger. Here $N$ indexes a family of instances solving the same task. Its meaning is chosen from the task description before either implementation is costed. In search, $N$ counts candidate items. In a linear system, $N$ can be the matrix dimension, so an explicitly stored dense matrix contains $N^2$ entries. The classical and quantum procedures are compared along the same family, at the same accuracy and with the same required output. A complexity bound can depend on several quantities even after $N$ has been chosen \cite{bernstein1997complexity,dalzell2025book}.

For an explicit list of $N$ values with $b$ bits per value, the input length is $n=Nb$ bits. Encoding a normalized vector of these values as amplitudes requires $q=\lceil\log_2 N\rceil$ data qubits. Doubling $N$ adds one data qubit, while a preparation procedure that reads each value once must perform twice as many reads. The encoding and access assumptions therefore enter the cost of preparing and using the input \cite{plesch2011stateprep,zhang2022stateprep,giovannetti2008qram,aaronson2015fineprint,faryad2026input}.

\subsubsection*{How parameters vary with size}

Table~\ref{tab:cost-scaling-parameters} lists the parameters used in this analysis. For each case, the task contract specifies which quantities stay fixed, which vary with $N$, and which can vary independently. A parameter whose dependence on $N$ is unspecified remains explicit in the bound. Circuit resources, such as the number of gates or oracle calls, are then calculated for the chosen implementation.

\begin{table}[t]
\caption{Parameters of the cost comparison and their dependence on problem size.}
\label{tab:cost-scaling-parameters}
\centering\footnotesize
\setlength{\tabcolsep}{3pt}
\begin{tabularx}{\columnwidth}{@{}l>{\raggedright\arraybackslash}p{.29\columnwidth}>{\raggedright\arraybackslash}X@{}}
\toprule
Parameter & Meaning & As $N$ increases \\
\midrule
$N$ & Declared size & Indexes the same instance family for both procedures. \\
$b$, $n$ & Bits per entry and total input bits & An explicit list has $n=Nb$; $b$ can grow if finer input precision is required. \\
$q$ & Data-register width & Amplitude encoding uses $\lceil\log_2 N\rceil$ data qubits; ancillary qubits add to circuit width. \\
$\varepsilon$ & Allowed error & Can stay fixed or decrease, depending on the accuracy target. \\
$\delta$ & Failure probability & A smaller tolerance can require extra repetitions or amplification. \\
$s$, $r$ & Row sparsity and matrix rank & Both can remain bounded or grow with matrix dimension. \\
$\kappa$ & Condition number & The family specifies how ill-conditioned the systems can become. \\
$t$ & Simulated time & The physical time interval can stay fixed or grow with size. \\
$p$ & Event probability & Can decrease for rarer events, raising the cost of relative-error estimation. \\
Output length & Requested result size & One fixed-precision scalar has fixed length; a full vector has $N$ components. \\
$M$ & Related tasks & Fixed at one in this study; a task may require multiple runs. \\
\bottomrule
\end{tabularx}
\end{table}

For example, a procedure with cost $O(\log^2 N/\varepsilon)$ has an $O(\log^2 N)$ bound if the allowed error stays fixed as $N$ grows. If the task instead requires $\varepsilon=1/N$, doubling the problem size also halves the error tolerance. Substituting this requirement gives $O(N\log^2 N)$ for the same procedure. If accuracy can be chosen independently of size, the reported bound retains both $N$ and $\varepsilon$.

The same choice of parameter regime applies to both procedures. For a linear system this includes the sparsity, conditioning and accuracy assumptions \cite{harrow2009hhl,chakraborty2018blockencoded}. In estimation, tighter accuracy can require more samples or coherent queries; the applicable precision dependence follows from the access model \cite{montanaro2015mc,brassard1998counting}.

\subsubsection*{Cost of each computational stage}

Once the parameter regime is specified, the cost of each stage in Fig.~\ref{fig:workflows} follows from the number of times each operation is performed and the cost of one implementation. For a circuit, each subroutine is decomposed into gates from the declared elementary set.

Grover search illustrates how a query count becomes a gate count for a specified implementation. Consider one marked item among $N=2^{20}\approx 10^6$ candidates, indexed by a register of $q=20$ qubits. The algorithm performs about $(\pi/4)\sqrt{N}\approx 804$ iterations, each consisting of one call to the marking oracle and one diffusion step \cite{grover1996search}. The query model charges each oracle call as a single query, so its cost is the number of iterations. The circuit model instead charges the gates of both operations: if the oracle uses $G_f(q)$ elementary gates and the diffusion step $G_D(q)$, the search applies about $804\,[G_f(20)+G_D(20)]$ gates. Doubling $N$ multiplies the number of iterations by $\sqrt{2}$ but adds only one qubit to each operation, so the count grows as $\Theta(\sqrt{N})\,[G_f(\log_2 N)+G_D(\log_2 N)]$ under the stated circuit and gate model. This count covers only the gates applied in the \emph{QPU + Classical Control} block of Fig.~\ref{fig:workflows}. State preparation, measurement, verification, and any additional circuit executions are accounted for according to the complete workflow. The oracle term depends on the function and access structure implemented by the task. A predicate computed by a circuit of polylogarithmic size preserves the quadratic reduction of the query count up to polylogarithmic factors. A direct lookup over an explicit $N$-entry table instead touches every entry in each call, using $O(N)$ word-controlled operations (Sec.~\ref{subsec:construction-execution-costs}), so the oracle term dominates the gate count.

The same accounting charges the classical work of input preparation, synthesis and compilation during construction, the operations performed in each run, and the final processing required to deliver the output \cite{plesch2011stateprep,nation2025benchpress}. The end-to-end model in the next subsection combines these costs with the number of runs needed to meet the accuracy and reliability requirements.

\subsection{Unified End-to-End Cost Model}
\label{subsec:unified-e2e-cost-model}

The preceding analysis provides the basis for a unified cost account. The
starting point is the conventional complexity of solving one problem instance.
For a classical algorithm, this cost is normally reported as the running time
of an already specified program, including input-dependent preprocessing,
iterations, memory operations, and the production of its output. The model retains this
convention and applies the same decomposition to both procedures, making the
preparation and repeated execution of a quantum circuit explicit
\cite{bernstein1997complexity,dalzell2025book}.

Here $N$ denotes the declared size parameter. Precision, failure probability and instance structure are fixed by the contract even when suppressed in the notation. All records in this corpus concern one task on one input. On the reference machine of Sec.~\ref{subsec:computational-models-workflows}, the end-to-end cost of procedure $X$ is
\begin{equation}
 C_X^{\mathrm{E2E}}(N)=C_X^{\mathrm{build}}(N)
 +\sum_{r=1}^{R_X(N)}C_{X,r}^{\mathrm{run}}(N)
 +C_X^{\mathrm{post}}(N),
 \label{eq:unified-e2e-model}
\end{equation}
where:
\begin{itemize}
    \item $C_X^{\mathrm{E2E}}(N)$ is the total operation count for completing the task at size $N$, with $X=C$ for the classical procedure and $X=Q$ for the quantum procedure.
    \item $C_X^{\mathrm{build}}(N)$ is the construction cost for the instance. In Fig.~\ref{fig:workflows}, this includes any required classical \emph{Compilation} and \emph{Instance Preparation}, or quantum \emph{Generation \& Compilation}. A resource constructed once and reused across runs incurs this cost once.
    \item $R_X(N)$ is the number of runs required to meet the specified accuracy and failure probability. The index $r$ identifies an individual run.
    \item $C_{X,r}^{\mathrm{run}}(N)$ is the cost of run $r$. It covers \emph{CPU / GPU Execution}, including internal loops, for a classical run. The sum allows the cost to differ between runs.
    \item $C_X^{\mathrm{post}}(N)$ is the classical work required after the runs to deliver the requested output. It corresponds to the final processing in \emph{Classical Output} or \emph{Measurement \& Output}, such as combining measurement outcomes into an estimate.
\end{itemize}

For a quantum run, the execution blocks in Fig.~\ref{fig:workflows} give the following decomposition (with the dependence on $N$ suppressed):
\begin{equation}
 C_{Q,r}^{\mathrm{run}}
 = C_{Q,r}^{\mathrm{prep}} + C_{Q,r}^{\mathrm{prim}} + C_{Q,r}^{\mathrm{meas}}.
\end{equation}
The preparation term counts the operations of \emph{State Preparation}, which initialize the register and prepare the input state in run $r$. The primitive term counts the algorithmic gates, subroutines and associated classical control of \emph{QPU + Classical Control}. The measurement term counts the measurements in \emph{Measurement \& Output} that produce classical outcomes. These operations may be interleaved: if an intermediate measurement determines the next gate, the measurement is charged to $C_{Q,r}^{\mathrm{meas}}$ and the controller's decision to $C_{Q,r}^{\mathrm{prim}}$.

For example, if each run returns an outcome $z_r\in\{-1,+1\}$, obtaining $z_r$ is part of that run. Computing the estimate $\hat\mu=R_Q^{-1}\sum_{r=1}^{R_Q}z_r$ from the outcomes is classical postprocessing. This contributes to $C_Q^{\mathrm{post}}$ outside the run sum in \eqref{eq:unified-e2e-model}, and its cost can grow with $R_Q$.

The same accounting applies to a classical Monte Carlo estimate: generating a sample and evaluating the function belong to $C_{C,r}^{\mathrm{run}}$, while averaging the resulting values belongs to $C_C^{\mathrm{post}}$. For a deterministic algorithm that delivers the requested output in a single run, $R_C=1$ and $C_C^{\mathrm{post}}=0$.

An oracle query contributes its implementation cost before it can enter this account. When that implementation is unspecified, the comparison stays in the source's query model. Elapsed time additionally requires operation durations, communication, scheduling and parallelism assumptions \cite{dalzell2025book,nation2025benchpress}. The records use one task and the access architecture specified by its contract.

Equation~\eqref{eq:unified-e2e-model} is not used to compute exact operation counts for each algorithm, which the sources rarely permit. Its role in the assessment is to fix, before any comparison, what a cost bound must cover. Because every term is nonnegative, a lower bound on any one term, at its required frequency, is a lower bound on $C_X^{\mathrm{E2E}}$; an upper bound on $C_X^{\mathrm{E2E}}$ requires upper bounds on all terms, including the number of runs; and a bound on a single term, such as a query count for the primitive, leaves the others open. The same properties hold for both procedures, since both are charged on the same machine and in the same units. Section~\ref{sec:advantage-framework} turns them into rules that determine what a set of incomplete bounds supports.

\section{Quantum Advantage Assessment Framework}
\label{sec:advantage-framework}

The cost model of Section~\ref{sec:cost-model} specifies what the end-to-end cost of a procedure includes. A claim of quantum advantage further requires comparing two such costs, and this comparison is rarely direct. The quantum and classical procedures must solve the same task, whereas primitive speedups are often stated for a different input model, output or resource. The available evidence also consists mostly of asymptotic bounds rather than exact costs: upper bounds for particular algorithms and, less often, lower bounds valid for every admissible procedure. The conclusion that a comparison supports therefore depends on the task that is fixed, the bounds that are available and the direction in which they hold. The framework is built on the cost model: the contract fixes the arguments of \eqref{eq:unified-e2e-model} for both procedures, the inference rules bound the ratio of two such costs, the verdict and the speedup type or ceiling are statements about that ratio, and the diagnosis partitions the terms of the quantum account. It develops the remaining stages of Fig.~\ref{fig:assessment-overview}: the task contract fixes what is compared (Section~\ref{subsec:comparable-tasks}, stage~1), bounds on both costs constrain the end-to-end speedup (Section~\ref{subsec:comparison-bounds}, stage~3), decision rules turn those bounds into a verdict and a speedup type (Section~\ref{subsec:advantage-characterization}, stage~4), and the diagnosis identifies the cost that controls the comparison and the evidence that would resolve an open one (Section~\ref{subsec:bottleneck-failure-analysis}, stage~5).

\subsection{Task Contract and Classical Comparator}
\label{subsec:comparable-tasks}

Each assessment specifies a computational task and a classical alternative that meets its requirements. The need for well-defined performance measures and strong reference implementations is established in the literature on quantum speedup and benchmarking \cite{ronnow2014speedup,proctor2025benchmarking,tuziemski2026limits}. End-to-end analyses further show that access to inputs, the form of the returned answer, and the precision of that answer can determine the resulting complexity comparison \cite{dalzell2025book,montanaroPallister2016}. Each assessment therefore begins with a \emph{task contract}: the information supplied to the algorithm, the required result, the accepted error and failure probability, and the family of instances under consideration.

The output requirement deserves particular attention. Producing a quantum state encoding a solution, returning a sample from a distribution, estimating an observable, and explicitly writing a classical solution vector are different tasks unless a documented procedure converts one output into the other with its cost included. Quantum linear-system algorithms provide a familiar example: the distinction between accessing properties of a solution and recovering its full classical description affects both the method and its claimed complexity \cite{harrow2009hhl,dalzell2025book}. Similarly, an approximate classical answer and a quantum answer are comparable only when they satisfy the same error criterion, whether stated in terms of a norm, an additive tolerance, a relative tolerance, or another task-specific measure. Reliability requirements must also be aligned, including the success probability of randomized procedures.

Input access is treated through the information available to each procedure and the cost of providing the interface it uses. Explicit arrays, sampling access, quantum state inputs, and coherent oracles can support different operations. The assessment states the access assumptions for both procedures and charges the preparation or conversion required by their declared starting conditions \cite{dalzell2025book,herrero2026e2e}. A bound derived in an ideal query model is consequently reported as a query-model result until the corresponding oracle implementation and its costs are specified. Every record here concerns one task on one input; construction and repetition are charged within that task.

\begin{table}[t]
\caption{Task-contract fields checked before a quantum--classical cost comparison.}
\label{tab:comparison-contract}
\centering
\footnotesize
\setlength{\tabcolsep}{3pt}
\begin{tabularx}{\columnwidth}{@{}lX@{}}
\toprule
\textbf{Field} & \textbf{Requirement for comparison} \\
\midrule
Input & Same underlying problem information and declared access assumptions. \\
Output & Same required quantity, format, or justified conversion. \\
Accuracy & Compatible error notion and target tolerance. \\
Reliability & Compatible success or failure probability. \\
Instances & Same admissible input family and parameter regime. \\
Workload & One task on one input, with its required repetitions and construction. \\
Resource & Costs measured or converted under compatible resource models. \\
\bottomrule
\end{tabularx}
\end{table}

Table~\ref{tab:comparison-contract} summarizes the contract fields recorded in each evaluation. The assessed contract is the task that the source states for the claim under assessment. When that task does not establish a matched contract, the record lies outside comparison scope; a narrower matched contract stated by the source can be assessed as a separate variant. When the source outputs a quantum state, or takes quantum access to classical data as input, and claims or implies an advantage over classical computation for the assessed task, the record fixes the minimal classical interface that this comparison requires: a classical readout (an observable, a sample or a decision) with an accuracy target and, in place of quantum data access, classical input data. The record states this interface as an audit promise of the task, and the readout is then the justified conversion between the outputs. A quantum-state output lies outside comparison scope only when the source makes no comparison with classical computation for that task; a comparison stated only for another task of the same source does not count. When the source leaves free a parameter or access model that decides the comparison, such as dimension, accuracy, conditioning, sparsity or classical data access, the record can fix it; it is then an audit-restricted source-linked contract and states the restriction. A restriction that removes access that the source's task gives to the classical side, for example replacing an explicit model with independent samples, defines a constructed variant. Once the contract is fixed, a classical comparator is selected from algorithms that solve that task under admissible assumptions. Where several classical methods are available, the comparison uses the most competitive applicable bound supported by the evidence. The best-known comparator is the most competitive documented method for the contract. When the most competitive documented methods have no cost analysis at the contract's accuracy, a method that they outperform does not stand in for them, either for a best-known certificate or for a favorable comparison under a named premise; the missing evidence is then an admissible comparator. Each classical bound is annotated with its direction and whether it concerns a selected implementation or the whole task. Separations within restricted circuit classes, such as constant-depth circuits, concern circuit depth, which is not a resource measure of the cost model; they are reported in the diagnosis.

\subsection{Cost Bounds for the Matched Task}
\label{subsec:comparison-bounds}

The costs of the two procedures are compared in the same resource and with the same cost statistic. A bound for a particular algorithm can support a conclusion about that implementation; a bound proved for every procedure allowed by the contract can support a task-wide conclusion \cite{ronnow2014speedup,dalzell2025book,proctor2025benchmarking}.

\paragraph{End-to-end speedup}
For positive quantum and classical costs expressed in a compatible resource measure, the speedup factor is
\begin{equation}
S_{\mathrm{E2E}}(N)=
\frac{C_C^{\mathrm{E2E}}(N)}{C_Q^{\mathrm{E2E}}(N)}.
\label{eq:e2e-speedup}
\end{equation}
Both costs are taken from \eqref{eq:unified-e2e-model} for the same task. The dependence on precision, reliability, and instance structure is suppressed here but remains fixed by the task contract. A ratio above one indicates a quantum improvement for the specified comparison; a ratio below one favors the classical implementation. This interpretation requires the numerator and denominator to represent the same cost statistic, such as worst-case cost over the declared instance family, expected cost under a stated distribution, or cost for an individual instance. A worst-case comparison describes the cost functions over the declared family; an instance-wise comparison uses costs for each particular input \cite{ronnow2014speedup}.

\paragraph{Evidence for a speedup or a ceiling}
The speedup in \eqref{eq:e2e-speedup} is meaningful as a quantitative claim only to the extent that its two costs are supported. Here $L_X(N)$ and $U_X(N)$ denote valid lower and upper bounds on the same cost $C_X^{\mathrm{E2E}}(N)$, for $X\in\{C,Q\}$, in the declared resource and instance model. The quantity $L_{\mathrm{bk}}(N)$ denotes a lower bound on the cost of the best-known classical algorithm itself, which its tight cost provides when that cost is known. The algorithm and this bound are taken from published analyses: a bound that the assessor derives from the algorithm's structure, or a classical procedure constructed for the assessment, does not provide $L_{\mathrm{bk}}$. The evidence matrix in Table~\ref{tab:advantage-evidence-matrix} follows directly from bounding the numerator and denominator of a positive ratio. It separates the direction of an implication from the strength of the available sources.

\begin{table}[t]
\caption{Evidence-to-claim matrix for an admissible quantum--classical comparison. Each conclusion carries the algorithmic or computational-class scope of its supporting bounds.}
\label{tab:advantage-evidence-matrix}
\centering
\footnotesize
\setlength{\tabcolsep}{3pt}
\begin{tabularx}{\columnwidth}{@{}p{0.25\columnwidth}X@{}}
\toprule
\textbf{Available evidence} & \textbf{Supported inference} \\
\midrule
Classical $L_C$; quantum $U_Q$ & $S_{\mathrm{E2E}}\ge L_C/U_Q$. A diverging lower ratio certifies growing speedup within the bounds' scope. \\
Classical $U_C$; quantum $L_Q$ & $S_{\mathrm{E2E}}\le U_C/L_Q$. A bounded upper ratio excludes growing speedup for the evaluated quantum route; for every algorithm with the same interface only when $L_Q$ is valid for every allowed procedure (Proposition~\ref{prop:interface-ceiling}). \\
Best-known classical $L_{\mathrm{bk}}$; quantum $U_Q$ & The best-known classical algorithm costs at least $L_{\mathrm{bk}}/U_Q$ times the quantum route. A diverging ratio certifies the comparison with that classical procedure. \\
Lower and upper bounds for both & $L_C/U_Q\le S_{\mathrm{E2E}}\le U_C/L_Q$. The interval gives the strongest supported quantitative range. \\
Classical and quantum upper guarantees & Indeterminate. Ratio certification additionally requires the appropriate necessary-cost bound. \\
Partially specified costs & Indeterminate, with the bound or cost required for comparison identified. \\
\bottomrule
\end{tabularx}
\end{table}

For example, a quantum upper bound $O(N^2)$ combined with an applicable classical lower bound $\Omega(N^3)$ certifies a growing speedup under the same contract and resource measure. If the $\Theta(N^3)$ cost concerns a selected best-known classical procedure, the certificate has that procedure-relative scope. With both costs tight, $C_C(N)=\Theta(N^3)$ and $C_Q(N)=\Theta(N^2)$, the ratio is $\Theta(N)$ for the compared procedures. A pair of upper guarantees, $O(N^3)$ and $O(N^2)$, instead identifies the necessary-cost evidence required for a ratio certificate.

The scope annotation specifies the classical comparator, allowed access and charged resource \cite{dalzell2025book,ronnow2014speedup}. A quantum lower bound combined with a classical upper bound gives a speedup ceiling. Quantitative constants or measurements determine finite-size inequalities such as $S_{\mathrm{E2E}}(N)>1$ and locate crossover sizes.

\paragraph{Bounds from input and output requirements}
A task-wide ceiling combines a lower bound for every procedure satisfying the declared interface with an admissible classical upper bound. An implementation-specific lower bound gives the corresponding route-specific ceiling.

\begin{proposition}[Interface ceiling]
\label{prop:interface-ceiling}
For a fixed instance family, workload, accuracy, failure probability and cost statistic, $L_{\mathrm{in}}$ and $L_{\mathrm{out}}$ denote valid lower bounds on the total cost of every admissible quantum procedure, arising respectively from its input interface and output requirement. Both bounds must use this same contract and resource statistic. Then
\begin{equation}
C_Q^{\mathrm{E2E}}\ge\max\{L_{\mathrm{in}},L_{\mathrm{out}}\}.
\end{equation}
For an admissible classical comparator with $C_C^{\mathrm{E2E}}\le U_C$, and a positive denominator,
\begin{equation}
S_{\mathrm{E2E}}\le\frac{U_C}{\max\{L_{\mathrm{in}},L_{\mathrm{out}}\}}.
\label{eq:interface-ceiling}
\end{equation}
\end{proposition}

\begin{proof}
Each assumed bound lower-bounds the same total quantum cost, so their maximum does too. Dividing the classical upper bound by that maximum gives the ratio bound. For worst-case-over-input costs the two lower-bound witnesses need not be the same instance; a pointwise assertion requires both bounds on that instance. The maximum avoids assuming that the underlying costs are disjoint or additive.
\end{proof}

For explicitly stored data, an input bound $L_{\mathrm{in}}$ can be obtained by asking which entries a successful procedure must inspect. The following proposition gives a read bound shared by the classical and hybrid procedures on the reference machine.

\begin{proposition}[Explicit data]
\label{prop:explicit-data}
The instance consists of $N$ classical data items $x=(x_1,\dots,x_N)$ stored explicitly in the memory of the reference machine, with coprocessor initial state and external advice independent of unread items. The required classical answer has the following common-witness sensitivity: there is an instance $x$ such that, for each $i$, some instance $x^{(i)}$ that differs from $x$ only in item $i$ admits no output that is correct for both. Then every procedure that succeeds with probability at least $1-\delta$, with $\delta<1/2$, performs on $x$ at least $(1-2\delta)N$ memory reads in expectation, and hence $\Omega(N)$ operations between construction and execution.
\end{proposition} 
The proof is given in Appendix~\ref{app:cost-scaling-proofs}.

When a randomized query lower bound is available, its transfer to the controller supplies an input floor even for tasks whose read complexity grows sublinearly with $N$.

\begin{proposition}[Classical-access transfer]\label{prop:classical-transfer}
The instance consists of $N$ classical items $x=(x_1,\dots,x_N)$ stored in the memory of the
reference machine, so that the coprocessor receives information about $x$ only through
operations issued by the controller after memory reads. For a task relation $f$ with classical outputs,
$R_\delta(f)$ and $\bar R_\delta(f)$ denote its worst-case and expected randomized query complexity
with failure probability at most $\delta$. Then every hybrid procedure that succeeds with
probability at least $1-\delta$ on every instance performs at least $R_\delta(f)$ memory reads on some
instance in the worst case, and at least $\bar R_\delta(f)$ reads in expectation on some instance.
\end{proposition}

The proof is given in Appendix~\ref{app:cost-scaling-proofs}. The simulation reproduces the measurement outcomes conditional on the values read so far. Its internal computing time can be arbitrarily large because the bound concerns the number of input reads.

\noindent\emph{Remarks.} (i) Proposition~\ref{prop:explicit-data} is the special case obtained from the
sensitivity bound $\bar R_\delta(f)\ge(1-2\delta)N$ for answers sensitive to every item. (ii) The bound
transfers query lower bounds that are not linear: $\bar R_\delta(\mathrm{MEAN}_{N,\varepsilon})
=\Omega(\min\{N,\varepsilon^{-2}\})$ for case A55-2, and $\bar R_{1/3}(\mathrm{NAND}_N)=\Omega(N^{\alpha})$ with
$\alpha=\log_2\frac{1+\sqrt{33}}{4}$ (Santha) for case A66-2. (iii) A preloaded coherent-memory contract supplies input information directly through its oracle; the transfer premise specifies information arriving through controller-issued reads.

The applicable bounds depend on the input interface and the required output.
\begin{itemize}
\item Under the common-witness sensitivity and controller-only access hypotheses of Proposition~\ref{prop:explicit-data}, $L_{\mathrm{in}}=(1-2\delta)N$ is valid in worst-case expected work. Proposition~\ref{prop:classical-transfer} also supplies non-linear read lower bounds from randomized query complexity, using the matching query statistic. Compact formula and coherent-oracle contracts use the lower bounds justified by those access models.
\item Requiring an explicit list of $B$ output bits gives $\Omega(B/w)$ word writes for word size $w$, or $\Omega(K)$ writes for $K$ explicitly reported words. In expected work, the bound includes the success-probability factor. An implicit formula or quantum state is a different output contract.
\item Estimation and sampling lower bounds require their own access theorem: independent samples, copies of a specified unknown-state family, or coherent queries to an unknown unitary and its inverse are different resources. A circuit-use lower bound becomes a logical-work bound only when every allowed procedure must obtain its information through those calls and each call has a justified minimum cost.
\end{itemize}
For example, estimating a Bernoulli probability $p$ to relative error illustrates how the input interface determines the applicable bound. For fixed failure probability, independent Bernoulli samples require the sample count $R_{\mathrm{ind}}$ below for relative error $\varepsilon$ in the nonsaturated regime $0<p\le1/2$, $0<\varepsilon\le1/4$. A coherent amplitude oracle and its inverse support the query count $R_{\mathrm{coh}}$ under the corresponding black-box promises \cite{original33,brassard2002amplitude,original32}:
\begin{equation}
R_{\mathrm{ind}}=\Theta((p\varepsilon^2)^{-1}),\qquad
R_{\mathrm{coh}}=\Theta((\sqrt p\,\varepsilon)^{-1}).
\label{eq:readout-regimes}
\end{equation}
For additive error and means bounded away from zero and one, the respective orders are $\Theta(\varepsilon^{-2})$ and $\Theta(\varepsilon^{-1})$. These orders describe the lower and upper bounds in their respective sample and coherent-query models. A coherent estimation contract supplies a known preparation unitary and its inverse. For a copy-based or depth-restricted interface, a task-wide floor uses a theorem covering its allowed protocols, including collective measurements.

For $L=\max\{L_{\mathrm{in}},L_{\mathrm{out}}\}$, $U_C=O(L)$ gives a bounded ceiling and $U_C=O(L\,\mathrm{polylog}\,N)$ a polylogarithmic ceiling in the declared size. The latter excludes $N^\epsilon$ speedups for fixed $\epsilon>0$; it excludes a positive classical-cost-relative exponent $g$ only when $\log C_C^{\mathrm{E2E}}=\Omega(\log N)$. Determining the speedup type additionally requires evidence for the growth or tight order of the ratio.

\subsection{Verdict, Scope and Speedup Type}
\label{subsec:assessment-conditions}
\label{subsec:advantage-characterization}

The protocol assigns each conclusion the claim supported by its bounds, premises and computational scope. This follows classifications of speedup relative to a selected classical algorithm, the best available comparator or a computational class \cite{ronnow2014speedup}. Input access and implementation assumptions form part of that evidence \cite{aaronson2015fineprint,dalzell2025book}. The implications in Table~\ref{tab:advantage-evidence-matrix} determine the operational verdicts in Table~\ref{tab:assessment-verdicts}.

\begin{table}[t]
\caption{Operational verdicts. Each is qualified by its task, comparator, resource model, and stated conditions.}
\label{tab:assessment-verdicts}
\centering
\footnotesize
\setlength{\tabcolsep}{3pt}
\renewcommand{\arraystretch}{1.13}
\begin{tabularx}{\columnwidth}{@{}>{\raggedright\arraybackslash}p{0.33\columnwidth}X@{}}
\toprule
\textbf{Verdict} & \textbf{Evidence-based interpretation} \\
\midrule
Established advantage & Supported improvement under the declared contract and scope. \\
Advantage over best-known classical methods & The quantum upper bound grows more slowly than the tight cost, or a lower bound, of the specified best-known classical algorithm, giving a procedure-relative certificate. \\
Conditional advantage & Supported improvement within an explicitly defined parameter regime. \\
Advantage under a named hypothesis & Favorable result depends on an unestablished premise, recorded as (a)~a standard complexity hypothesis or (b)~an unproven interface or hardware assumption. \\
No claimed advantage within scope & Applicable bounds exclude the specified speedup type, for (i)~the evaluated route, or for every algorithm with the same interface with speedup (ii)~$O(1)$ or (iii)~at most polylogarithmic. \\
Indeterminate & The task permits comparison, but a cost or bound needed to decide the claim is missing. \\
Outside comparison scope & The available descriptions do not establish a matched task contract. \\
\bottomrule
\end{tabularx}
\end{table}

\paragraph{Decision rules}

A diverging lower bound on the speedup establishes a growing advantage within the scope of the classical lower bound. If that lower bound applies only to a selected best-known algorithm, the verdict names that comparator. A task-wide verdict requires a bound applicable to the entire admissible class.

A negative verdict records the domain of a speedup ceiling: (i)~the evaluated route; (ii)~every procedure with the stated interface under an $O(1)$ ceiling; or (iii)~every such procedure under a polylogarithmic ceiling. Level (ii) is universal when the $O(1)$ ceiling holds along the whole declared family, and parameter-restricted when it holds only with parameters such as dimension, accuracy, conditioning or sparsity fixed. Levels (ii) and (iii) require a quantum lower bound valid for all procedures satisfying the interface and an admissible classical upper bound. A polylogarithmic ceiling controls power-law growth in the declared size, with its relative-type implication determined by classical cost scaling. Finite-size gains are assessed through quantitative bounds sufficient to establish a ratio above one.

The conditional and hypothesis-dependent verdicts record two kinds of premise. A \emph{conditional advantage} has bounds valid in a stated regime relating parameters such as precision, conditioning and input size. An oracle model that defines the task is part of the contract, not a regime restriction. An \emph{advantage under a named hypothesis} includes a conjectured complexity premise or an assumed interface or hardware capability. A complexity premise may concern the assessed task directly or a problem that reduces to it by a published reduction, such as integer factoring for Pell's equation \cite{hallgren2007pell}. The record specifies which kind is used, together with its resource requirements \cite{dalzell2025book}. When both kinds of premise are present, the hypothesis-dependent verdict records the claim until that premise is discharged. Within each verdict, the comparator scope identifies an established or procedure-relative comparison.

An Indeterminate record specifies the evidence required to complete its assessment: oracle implementation, success amplification, parameter scaling, an admissible comparator or a necessary-cost bound. The protocol thus produces a concrete requirement for reassessment \cite{aaronson2015fineprint,ronnow2014speedup}. Records requiring a matched task contract receive the Outside comparison scope label. A source that specifies no accuracy or quality target, or outputs that are incompatible without a justified conversion, leave the contract unmatched. Lack of access to a source does not place a record outside comparison scope; it leaves the corresponding cost or bound missing.

\paragraph{Magnitude within the declared resource model}
A growing $S_{\mathrm{E2E}}(N)$ characterizes asymptotic improvement, whereas a finite-size improvement requires quantitative costs and their constants. The \emph{advantage type} uses classical cost as its scale. When $S_{\mathrm{E2E}}\to\infty$, the relative exponent is given by
\begin{equation}
g=\lim_{N\to\infty}\frac{\log S_{\mathrm{E2E}}(N)}{\log C_C^{\mathrm{E2E}}(N)}\in[0,1],
\label{eq:advantage-exponent}
\end{equation}
when the limit exists, so that $C_Q^{\mathrm{E2E}}=(C_C^{\mathrm{E2E}})^{1-g+o(1)}$; since both costs count at least one operation, $S_{\mathrm{E2E}}\le C_C^{\mathrm{E2E}}$ and $g\le 1$.

For logical gate counts, Proposition~\ref{prop:gate-set-topology} in Appendix~\ref{app:cost-scaling-proofs} gives conditions under which changing the elementary gate set or restricting qubit connectivity preserves $g$.

A record can also state a limsup comparison, labelled with its resource model and premises. For named complexity hypotheses, this records the supported subsequence statement. Certifying the limiting end-to-end type in \eqref{eq:advantage-exponent} requires matched costs and evidence for the limit. The corpus therefore has separate fields for hypothesis-qualified claim types, certified query-model types and end-to-end types.

Table~\ref{tab:advantage-scaling-types} lists the resulting types. The growth class of $S_{\mathrm{E2E}}$ in $N$ is still recorded as secondary information, since it describes the gain at a given problem size. Quantitative costs determine whether a bounded ratio exceeds one. For a gate-level or end-to-end type, the resource account includes the implementation and output operations required by that task \cite{dalzell2025book,aaronson2015fineprint}.

\begin{table}[t]
\caption{Advantage types, measured by the exponent $g$ of \eqref{eq:advantage-exponent} relative to the classical cost. The growth of $S_{\mathrm{E2E}}$ in $N$ is recorded as secondary information.}
\label{tab:advantage-scaling-types}
\centering
\footnotesize
\setlength{\tabcolsep}{3pt}
\begin{tabularx}{\columnwidth}{@{}lX@{}}
\toprule
\textbf{Advantage type} & \textbf{Criterion and interpretation} \\
\midrule
Bounded & $S_{\mathrm{E2E}}=\Theta(1)$: the ratio has constant asymptotic order; quantitative costs determine its value relative to one. \\
Subpolynomial & $S_{\mathrm{E2E}}\to\infty$ with $g=0$, i.e., $S_{\mathrm{E2E}}=(C_C^{\mathrm{E2E}})^{o(1)}$; e.g., logarithmic growth. \\
Polynomial & $0<g<1$: $C_Q^{\mathrm{E2E}}=(C_C^{\mathrm{E2E}})^{1/k+o(1)}$ with degree $k=1/(1-g)$; quadratic for $k=2$. \\
Superpolynomial & $g=1$: $C_Q^{\mathrm{E2E}}=(C_C^{\mathrm{E2E}})^{o(1)}$; e.g., polynomial quantum cost against exponential classical cost. \\
\bottomrule
\end{tabularx}
\end{table}

Every type carries its resource model. Query-model and end-to-end types have separate fields, and an end-to-end certificate includes the implementation account. Upper bounds such as $S=O(1)$ or $S=O(\mathrm{polylog}\,N)$ populate the ceiling field. Each speedup-type field is Not determined until matching evidence determines its type; a certificate can also specify an interval for $g$.

Measuring the type against $N$ alone can mislead when the classical cost is exponential in the size of the input. For example, Grover search operates over an implicitly specified space of $2^n$ candidates, given by an oracle circuit on $n$ bits. Exhaustive classical search costs $\widetilde{\Theta}(2^n)$ and the quantum route $\widetilde{\Theta}(2^{n/2})$, so the speedup $\widetilde{\Theta}(2^{n/2})$ is superpolynomial in the input length $n$. Yet the quantum cost is only the square root of the classical one: $g=1/2$, a quadratic advantage. Conversely, constant or polylogarithmic quantum query cost against a polynomial number of classical queries gives $g_{\mathrm{queries}}=1$, even when the query-count ratio is only polynomial in the dimension. A76-1 and A78-1 record this query-relative degree alongside their explicit-output and implementation costs.

\paragraph{Scope and evidential traceability}
A verdict is accompanied by three independent annotations:
\begin{enumerate}
\item \textbf{Claim and comparator scope:} the tested advantage type and whether the evidence applies to a specific implementation, a family of algorithms, an oracle/query model, or a broader class of comparators.
\item \textbf{Conditions:} the allowed input family, parameter regime, access architecture, accuracy, success probability, and reuse assumptions on which the conclusion depends.
\item \textbf{Evidence:} the cited source and result, the available upper or lower bounds, and any missing derivation or implementation cost needed to support the end-to-end conclusion.
\end{enumerate}
These annotations connect mathematical strength to evidence provenance. Each theorem is linked to its stated assumptions and to the interface used in the record, so stronger bounds or implementations can update the corresponding assessment. The diagnosis then identifies the cost component or competing classical method controlling the comparison.

\subsection{Diagnosis of the Controlling Cost}
\label{subsec:bottleneck-failure-analysis}

An advantage assessment is more informative when it identifies \emph{why} a reported primitive speedup survives, weakens, or disappears after the complete workflow of Fig.~\ref{fig:workflows} is considered. The relevant bottleneck is the cost component or competing method controlling the quantum--classical comparison under the same task contract. This distinction is central to end-to-end algorithm analysis, particularly when input access, output requirements, or implementation overheads are omitted from primitive complexity statements \cite{dalzell2025book,aaronson2015fineprint,herrero2026e2e}. The four diagnostic mechanisms in Table~\ref{tab:failure-mechanisms} identify the basis for each verdict. Several mechanisms may apply to one comparison. Each diagnosis specifies whether the limiting cost is shared by both procedures or arises only in the quantum implementation. A supported advantage records no limiting mechanism; a cost that restricts its type, its parameter regime or its end-to-end extension is reported in the diagnosis.

\begin{table}[t]
\caption{Mechanisms that limit quantum speedup.}
\label{tab:failure-mechanisms}
\centering
\footnotesize
\setlength{\tabcolsep}{3pt}
\renewcommand{\arraystretch}{1.12}
\begin{tabularx}{\columnwidth}{@{}p{0.32\columnwidth}X@{}}
\toprule
\textbf{Mechanism} & \textbf{What the assessment checks} \\
\midrule
\mechInterface & The declared input and output interfaces offset the primitive improvement: input loading or construction, per-query memory or data access, and output extraction, including readout repetitions and tomography. \\
\mechOverhead & Implementation costs outside the data interface dominate: circuit generation and compilation, gate synthesis and routing, success amplification, classical control, or fault-tolerant execution. \\
\mechScaling & Required precision or instance parameters change with problem size and erode the proposed separation. \\
\mechClassical & A stronger admissible classical method, including a dequantized algorithm, narrows or removes the claimed speedup. \\
\bottomrule
\end{tabularx}
\end{table}

\paragraph{Component-level diagnosis}
For an additive resource measure, the quantum end-to-end account of \eqref{eq:unified-e2e-model} can be partitioned into nonnegative, nonoverlapping components $C_{Q,j}$, including construction, loading, quantum processing, extraction, and classical processing, with all required repetitions already incorporated. Identically zero components are omitted. Sources often report the cost of a single dominant primitive, which raises the question of when one component determines the speedup type. The ratio $S_j=C_C^{\mathrm{E2E}}/C_{Q,j}$ denotes the speedup that component $j$ alone would allow.

\begin{proposition}[Dominant component]
\label{prop:dominant-component}
The number $K$ of components is independent of $N$, and the component costs are pairwise comparable, in the sense that each ratio $C_{Q,j}/C_{Q,k}$ has a limit in $[0,\infty]$, as for functions in a Hardy field. Then
\begin{equation}
\frac{1}{K}\min_j S_j(N)\le S_{\mathrm{E2E}}(N)\le\min_j S_j(N),
\label{eq:component-speedup-ceiling}
\end{equation}
there is a component $j^\ast$ with $C_{Q,j}=O(C_{Q,j^\ast})$ for every $j$, so that $S_{\mathrm{E2E}}=\Theta(S_{j^\ast})$. Whenever a speedup type is defined, it is therefore the type controlled by that component; a vanishing or unclassified ratio is not assigned a favorable type.
\end{proposition}

\begin{proof}
The bounds follow from $\max_jC_{Q,j}\le\sum_jC_{Q,j}\le K\max_jC_{Q,j}$. Comparability yields a component $j^\ast$ whose cost is maximal up to a constant for all large $N$, so $\min_jS_j=\Theta(S_{j^\ast})$ and, with $K$ fixed, $S_{\mathrm{E2E}}=\Theta(S_{j^\ast})$. A constant factor changes neither the exponent $g$ nor whether the speedup is bounded.
\end{proof}

A supported bound $C_{Q,j}(N)=\Omega(C_C^{\mathrm{E2E}}(N))$ gives an $O(1)$ speedup ceiling for the assessed implementation; a component growing faster than the classical cost makes the ratio tend to zero. Component-level diagnosis therefore compares a necessary quantum cost with an admissible classical upper cost. This identifies the component controlling the comparison with the chosen baseline.

\paragraph{Attributing the mechanism}
\emph{\mechInterface} identifies an input, access or output operation controlling the complete procedure. Its account includes the construction, use and within-task reuse required by the declared interface \cite{aaronson2015fineprint,dalzell2025book,herrero2026e2e}. \emph{\mechOverhead} identifies implementation and execution charges such as compilation, synthesis, routing, amplification, control or fault-tolerant execution; per-query access and readout repetitions are assigned to \emph{\mechInterface}. Resource analyses quantify how these costs enter fault-tolerant comparisons \cite{babbush2021focus}.

Each diagnosis also records whether the limiting cost is \emph{shared} by both procedures or \emph{specific to the quantum route}. Reading $N$ explicitly supplied data items is a shared cost when the common-witness sensitivity hypothesis or a matching linear transfer lower bound holds: the classical comparator pays it as well, and the bound applies to every admissible quantum procedure (Proposition~\ref{prop:explicit-data}). Queries to a quantum memory, readout repetitions, and tomography are quantum-specific: a better quantum algorithm could reduce them. A shared limiting cost bounds the advantage of every algorithm with the same interface. A quantum-specific cost bounds the evaluated route, and every procedure only when a lower bound shows that all procedures under the declared restriction pay it, as for the fixed query depth of A01-3.

\emph{\mechScaling} is diagnosed by restoring the dependencies of the complete cost on accuracy and instance parameters. A primitive may improve scaling in dimension while its dependence on precision, condition number, or another quantity becomes decisive in the task's actual parameter regime. The analysis of quantum finite-element algorithms by Montanaro and Pallister is a concrete precedent: imposing a common target accuracy can change the apparent separation \cite{montanaroPallister2016}. \emph{\mechClassical} instead changes the classical cost in the numerator of the speedup ratio: improved classical algorithms may remove an advantage suggested by an earlier baseline even when the quantum implementation itself is unchanged. Quantum-inspired recommendation and low-rank matrix algorithms provide documented examples under explicitly specified sampling-access assumptions \cite{tang2019,tang2021qpca,chia2022}. These access assumptions must be checked as carefully as the corresponding quantum ones.

\paragraph{Illustrative diagnosis}
In a hypothetical exact-search workflow over $N$ explicitly supplied entries, the required output is an entry matching a given key or a report that no match exists. In this example, an admissible classical implementation costs $\Theta(N)$ and a quantum search primitive costs $\widetilde{O}(\sqrt{N})$ \emph{under its implemented access contract}. The example further assumes that preparing an instance-specific lookup structure for a single quantum task costs $\Theta(N)$ in the same additive resource measure. The quantum end-to-end cost is then $\Theta(N)+\widetilde{O}(\sqrt{N})=\Theta(N)$, giving a bounded speedup ceiling. The interface also supplies a task-wide argument: the answer is sensitive to every entry, so every algorithm with this interface performs $\Omega(N)$ operations (Proposition~\ref{prop:explicit-data}), and Proposition~\ref{prop:interface-ceiling} with $U_C=\Theta(N)$ gives $S_{\mathrm{E2E}}=O(1)$. Table~\ref{tab:illustrative-bottleneck} records the diagnosis. Quantitative constants determine the bounded ratio. A compact predicate computed by a circuit supplies the implicit-access search contract described in Sec.~\ref{subsec:advantage-characterization}, with its own oracle implementation and quadratic query advantage.

\begin{table}[t]
\caption{Illustrative single-instance assessment of exact search over $N$ explicitly supplied entries. The assumed construction cost is shown alongside the task-wide read floor supporting the verdict.}
\label{tab:illustrative-bottleneck}
\centering
\footnotesize
\setlength{\tabcolsep}{3pt}
\begin{tabularx}{\columnwidth}{@{}lX@{}}
\toprule
\textbf{Assessment field} & \textbf{Result} \\
\midrule
Classical solution & $C_C^{\mathrm{E2E}}=\Theta(N)$ \\
Quantum construction & $C_Q^{\mathrm{build}}=\Theta(N)$ \\
Quantum primitive & $\widetilde{O}(\sqrt{N})$ \\
Quantum total & $C_Q^{\mathrm{E2E}}=\Theta(N)$ \\
Verdict & No claimed advantage within scope, level~(ii): $S_{\mathrm{E2E}}=O(1)$ for every algorithm with this interface (Proposition~\ref{prop:interface-ceiling}, $U_C=\Theta(N)$). \\
Mechanism & \mechInterface; reading the $N$ entries is a cost shared by both procedures. \\
\bottomrule
\end{tabularx}
\end{table}

Every diagnosis records its supporting bound, comparator and parameter regime. Verified evidence gaps populate the corresponding requirement fields, and counterfactual cost analysis identifies the parameter or implementation improvements that would enable a growing ratio.

\paragraph{Decisions produced by the framework}
Applied to a reported algorithm, the procedure returns six decisions by explicit rules, which confine the remaining judgment to identifiable choices such as the contract or parameter regime: whether a matched contract and an admissible comparator exist; whether the available bounds certify a speedup, cap it or leave it open; the scope of the conclusion, from one route through the best-known classical method to every procedure with the declared interface; the speedup type, or the ceiling when no type is supported, in each resource model; the cost component that controls the comparison and whether both procedures pay it; and the bound or cost whose availability would change the verdict. Section~\ref{sec:results} applies these rules to each record.

\section{Results: Contract-Scoped Evidence Across Algorithmic Families}
\label{sec:results}

\subsection{What the Evidence Establishes}
\label{subsec:results-overview}

The framework is applied three times. The authors audited \AuditScientific{} algorithm--contract records manually against their primary sources (Sections~\ref{subsec:results-overview}--\ref{subsec:results-speedup-regions}). The same rules, written as a frozen prompt, were then applied blind to these records (Section~\ref{subsec:results-prompt}) and to the \LLMZooEntries{} entries of the Quantum Algorithm Zoo (Section~\ref{subsec:results-zoo}). The \AuditScientific{} manual and \AutoAssessments{} automated assessments share algorithms and sources and include deliberate contract variants, so they are neither that many distinct algorithms nor statistically independent observations. They test whether the procedure applies across task families, access models and output requirements and whether its rules can be reproduced by an assessor that does not know the authors' decisions. They do not estimate how often published quantum algorithms achieve an advantage.

The algorithms were selected from the literature with a citation-based protocol. Candidates were drawn from the survey of Dalzell \emph{et al.} \cite{dalzell2025book}, Montanaro's overview \cite{montanaro2016} and the Quantum Algorithm Zoo \cite{zoo}, supplemented by citation searches. An algorithm was eligible if its source claims a computational cost advantage and the algorithm appears in one of the two surveys or its source has at least 100 citations (50 from 2021 onward). Within each of ten application areas, the most-cited eligible algorithms were taken up to a fixed quota, and entries that described alternative routes of an algorithm already retained were assessed within that algorithm's records (Supplementary Section~1). When the same algorithm admits different input access or output requirements, each was recorded as a separate contract. The authors audited every record manually against its primary sources, and this audit forms the register. It contains \AuditDocumented{} Documented records, which assess an algorithm on the task its defining source states, and \AuditVariants{} records that the corpus classification labels Controlled variants; the origin of each evaluated contract is recorded separately. A01-2 is an additional illustrative search contract outside the counts. The records cover \AuditTaskFamilies{} task families and \AuditTaskSubfamilies{} subfamilies (Supplementary Table~2).

The central result is a contrast between two kinds of evidence. Across the \AuditScientific{} records, \AuditEstablished{} advantages are established, and all of them are query separations: they hold when the quantum and classical procedures access the same oracle and their costs are counted in oracle queries. No record establishes the type of its end-to-end speedup. This is a conclusion about the available evidence, not a limitation of the procedure. Certifying an end-to-end type requires, for the same contract, a complete upper bound on the quantum cost and a necessary-cost bound on the classical side, tight enough to fix the exponent $g$ (Table~\ref{tab:advantage-evidence-matrix} and \eqref{eq:advantage-exponent}); the framework would assign the type from such bounds, but for no audited record did the sources and models examined supply a compatible pair. The register does not complete such costs where the sources do not permit it. The evidence is nonetheless informative at the end-to-end level. The \AuditNegative{} negative records carry a ceiling: the complete costs show that the speedup cannot grow beyond a stated limit, even though its exact size remains open. The procedure therefore does three distinct things with the same rules: it certifies a separation where matched bounds exist, bounds the speedup where an interface or a classical method imposes a ceiling, and withholds certification, naming the missing bound, where the guarantees are incomplete.

\begin{figure}[!t]
  \centering
  \includegraphics[width=\ifarXiv0.55\textwidth\else\columnwidth\fi]{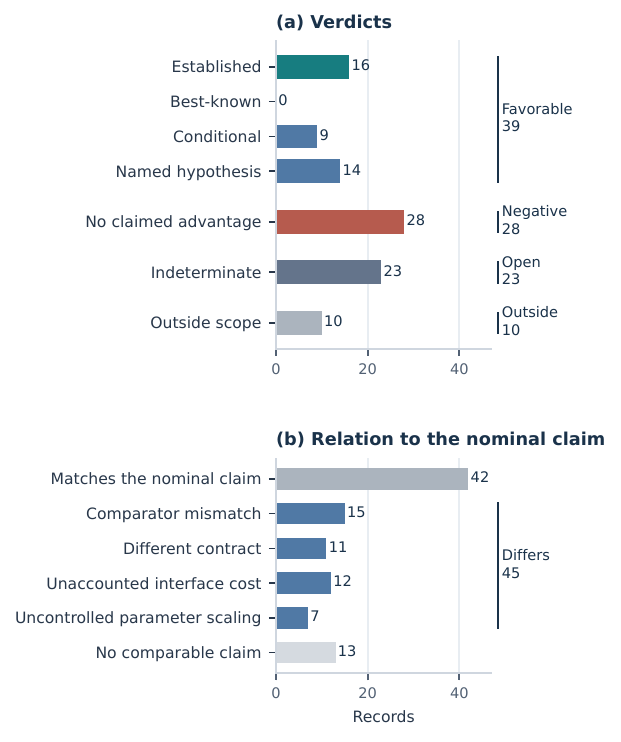}
  \caption{Outcomes of the \AuditScientific{} audited records. (a) Verdicts, grouped into favorable, negative, open (indeterminate) and outside comparison scope. (b) Relation of each assessment to the nominal claim of its source; the four middle bars give the assumption that produces each difference.}
  \label{fig:results-verdicts}
\end{figure}

Fig.~\ref{fig:results-verdicts}(a) summarizes the verdicts, which use the categories of stage~4 in Fig.~\ref{fig:assessment-overview}. The \AuditFavorable{} favorable assessments comprise \AuditEstablished{} established advantages, \AuditConditional{} conditional advantages and \AuditNamed{} advantages under named hypotheses; each carries the model, parameter regime or hypothesis under which it holds. No record qualifies as an advantage over best-known classical methods. That verdict requires a necessary cost for the best-known classical method, and none of the candidate records has one. The \AuditNegative{} negative assessments state that the claimed speedup cannot be obtained under the evaluated contract. The \AuditIndeterminate{} indeterminate comparisons are not failures of the claims: each names the bound, typically a classical lower bound or a complete quantum cost, whose absence leaves the comparison open. The \AuditOutside{} records outside comparison scope concern tasks without a matched classical counterpart, such as a quantum-state output compared only with earlier quantum methods.

Each assessment is also compared with the nominal claim of its source. The two agree in \AuditCoincidences{} records and differ in \AuditDiscrepancies{}; for the remaining \AuditNotCompared{} records the source makes no comparable claim. The coded differences concern assumptions rather than calculations. They come from what a claim leaves implicit (Fig.~\ref{fig:results-verdicts}(b)): a comparator mismatch, where the classical baseline is not the most competitive admissible one (\AuditDiscComparator{} records); a different contract, where the task or access model differs from the one the claim describes (\AuditDiscContract{}); an unaccounted interface cost (\AuditDiscInterface{}); or uncontrolled parameter scaling, where a parameter assumed fixed grows with the problem (\AuditDiscParameter{}). Recording which of these assumptions produces each difference tells a reader what would have to change for the original claim to hold.

Several records show why a verdict can remain open even when strong results exist on both sides. For finite-element estimation (A81-1), quantum and classical methods both have proved upper bounds, but no necessary classical cost was identified at the required accuracy, so the ratio of the two cannot be certified and the record is Indeterminate. Berry's ODE algorithm (A79-1) is Indeterminate for a different reason: its theorem requires a stability condition that the Hamiltonian route of the comparison does not satisfy, so the theorem cannot be applied to that route. Shor's factoring and order-finding algorithms (A47-1, A50-1) have a complete polynomial quantum cost, including circuit generation and classical postprocessing \cite{shor1997factoring}, but no proved classical lower bound; their advantage rests on the hardness of factoring. A51-1 inherits the same premise through a published reduction, and A54-1 names the conjectured classical unpredictability of shifted Legendre sequences.

Many records share their evidence. The register groups them into \AuditProvenanceGroups{} provenance groups that share a source or a reduction; \AuditPositiveGroups{} of these groups contain positive verdicts. The unstructured-search group alone contains \AuditSearchQueryPositive{} of the \AuditQueryPositive{} established or conditional records. These records show how one mechanism carries over to several contracts, and counting them as independent evidence would overstate the diversity of the underlying results.

\subsection{How Access and Output Change the Verdict}
\label{subsec:results-contract-pairs}
\label{subsec:results-negative-ceilings}

\begin{figure*}[!t]
  \centering
  \includegraphics[width=0.75\textwidth]{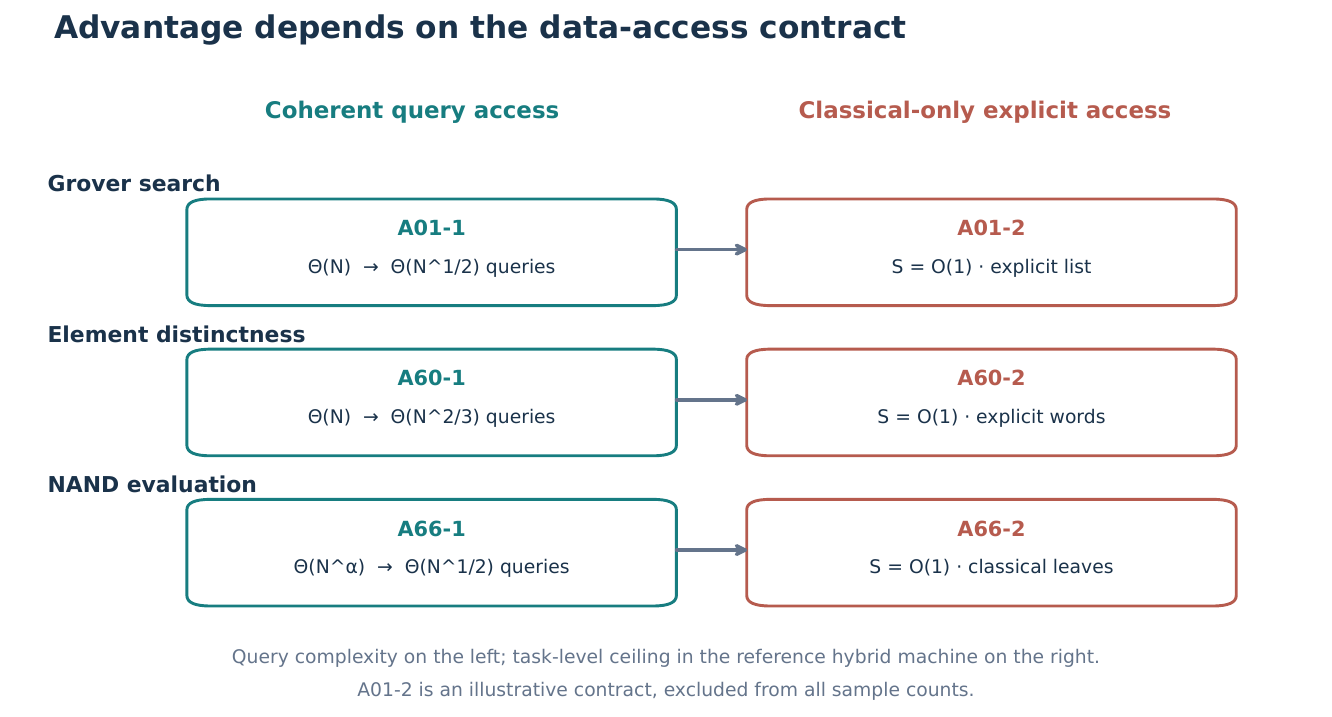}
  \caption{Contract-dependent assessments for three representative problems. Coherent oracles support established query-model advantages; controller-mediated explicit input gives bounded end-to-end speedup ceilings. A01-2 supplies an illustrative search comparison alongside the scientific sample.}
  \label{fig:results-contracts}
\end{figure*}

The paired records show most directly how the contract determines the conclusion. Fig.~\ref{fig:results-contracts} compares three problems under two kinds of input access: a coherent oracle that the quantum procedure can query in superposition, and explicit data stored in classical memory that reach the coprocessor only through reads issued by the classical controller.

\paragraph{Element distinctness (A60-1/A60-2)}
Both contracts ask whether any two of $N$ input words are equal. With a coherent value oracle (A60-1), the quantum algorithm needs polynomially fewer queries than any classical one, and matching lower bounds on both sides establish a polynomial query advantage \cite{ambainis2007ed}. With the words stored explicitly in classical memory (A60-2), the situation changes. Proposition~\ref{prop:classical-transfer} shows that every hybrid procedure, quantum or not, must read a constant fraction of the words, because the coprocessor learns about the input only through the controller's reads. A classical hash table already solves the task in a time proportional to that reading cost. Proposition~\ref{prop:interface-ceiling} then bounds the end-to-end speedup by a constant. The quantum algorithm has not become slower: the cost that decides the comparison is now the reading of the input, which both procedures pay.

Grover search (A01-1/A01-2), balanced NAND-tree evaluation (A66-1/A66-2) and mean estimation (A55-1/A55-2) follow the same pattern \cite{grover1996search,farhi2008nand,childs2009nand,audit_arxiv_1005_1601}. Each has an established query advantage with a coherent oracle and a bounded end-to-end ceiling when its data are explicit, because reading the input then costs every procedure about as much as the classical algorithm needs in total. Appendix~\ref{app:transfer-applications} gives the bounds for A55-2, A60-2 and A66-2.

\paragraph{Hamiltonian simulation (A37-1/A37-2)}
Changing the requested output can also change the verdict. For a local Hamiltonian with a compact description, estimating a single observable (A37-1) can encode any computation in BQP, so a separation holds under the hypothesis $\mathsf{BPP}\ne\mathsf{BQP}$ for the promised task family \cite{lloyd1996simulators}. Asking instead for the full evolved state as a classical vector of $N=2^n$ amplitudes (A37-2) creates a cost that no algorithm can avoid: writing the output takes time proportional to $N$, and some states of the same family require every amplitude. In the stated parameter regime, a classical propagator produces the same vector at a cost larger only by polylogarithmic factors, so the speedup for the full-vector task is at most polylogarithmic. The diffusion contract A79-3 reaches the same conclusion for a full classical solution vector. Appendix~\ref{app:full-output} gives both arguments. A short description of the problem therefore does not remove the cost of an explicit answer, and an observable and a full state are different tasks that require separate assessments.

\begin{table}[t]
\centering
\caption{Primary scope and mechanism of negative assessments.}
\label{tab:negative-assessments}
\begin{tabularx}{\columnwidth}{@{}Xr@{}}
\toprule
\textbf{Primary scope} & \textbf{Cases} \\
\midrule
(i) Evaluated route only & 8 \\
(ii) Task-level, universal & 3 \\
(ii) Task-level, parameter-restricted & 10 \\
(iii) Polylogarithmic ceiling & 7 \\
Total & 28 \\
\midrule
\textbf{Primary mechanism} & \textbf{Cases} \\
\midrule
Shared interface & 17 \\
Route-specific interface & 4 \\
Classical competition & 6 \\
Quantum overhead & 1 \\
Total & 28 \\
\bottomrule
\end{tabularx}
\end{table}

The \AuditNegative{} negative assessments differ in how much they exclude (Table~\ref{tab:negative-assessments}). The \AuditTierRoute{} level-(i) negatives concern only the evaluated quantum route: a different algorithm for the same task could still do better. The \AuditTierBounded{} level-(ii) negatives bound the speedup of every procedure under the declared contract by a constant; \AuditTierUniversal{} of them hold for the whole task and \AuditTierRestricted{} hold in a stated parameter regime. The \AuditTierConditional{} level-(iii) negatives allow at most a polylogarithmic speedup in the declared size, under a stated family and precision. A bounded ceiling excludes a growing advantage but does not exclude a constant-factor gain at a particular size; deciding that requires quantitative costs for a specified implementation.

These negatives come from a purposive collection and should not be read as a failure rate of published algorithms. \AuditNegVariants{} of them evaluate deliberately constructed variant contracts, and \AuditNegRestricted{} evaluate Documented records in an audit-restricted regime (A06-1, A07-1, A08-1, A09-1, A13-1, A24-1 and A34-1). The remaining seven are five comparisons of specific implementations (A05-1, A10-1, A11-1, A12-1 and A59-1) and two tasks stated by their sources (A25-1 and A26-1). Thus \AuditNegProbes{} of the \AuditNegative{} negatives test what happens when access, output or a parameter is changed on purpose.

The limiting mechanism shows what controls each negative. In \AuditMechShared{} records it is an interface cost that both procedures pay, usually reading the input or writing the output; in \AuditMechRoute{} it is an interface cost specific to the evaluated quantum route; in \AuditMechClassical{} a better classical algorithm removes the advantage; and in \AuditMechOverhead{} a quantum implementation overhead does. Shared interface costs dominate, which is consistent with the paired records above: the decisive cost is more often the exchange of data with the classical world than the quantum computation itself.

\subsection{Magnitude and Depth Dependence of Query Advantages}
\label{subsec:results-speedup-regions}

\begin{figure*}[!b]
  \centering
  \begin{minipage}[t]{.53\textwidth}
    \textbf{(a)}\par
    \includegraphics[width=\linewidth]{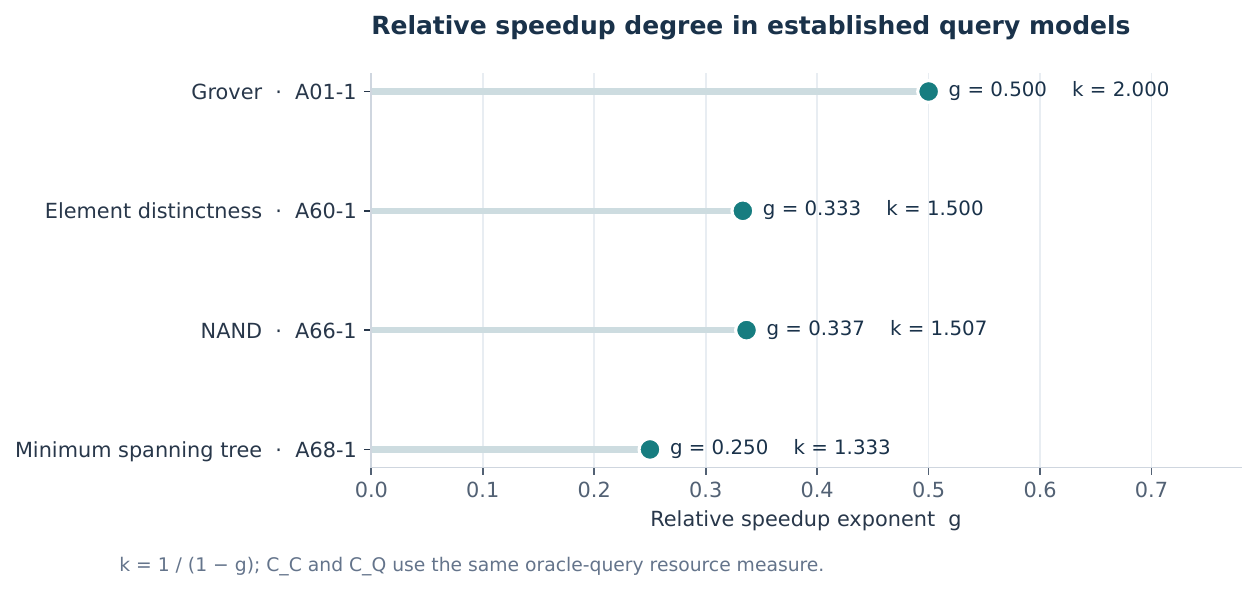}
  \end{minipage}\hfill
  \begin{minipage}[t]{.46\textwidth}
    \textbf{(b)}\par
    \includegraphics[width=\linewidth]{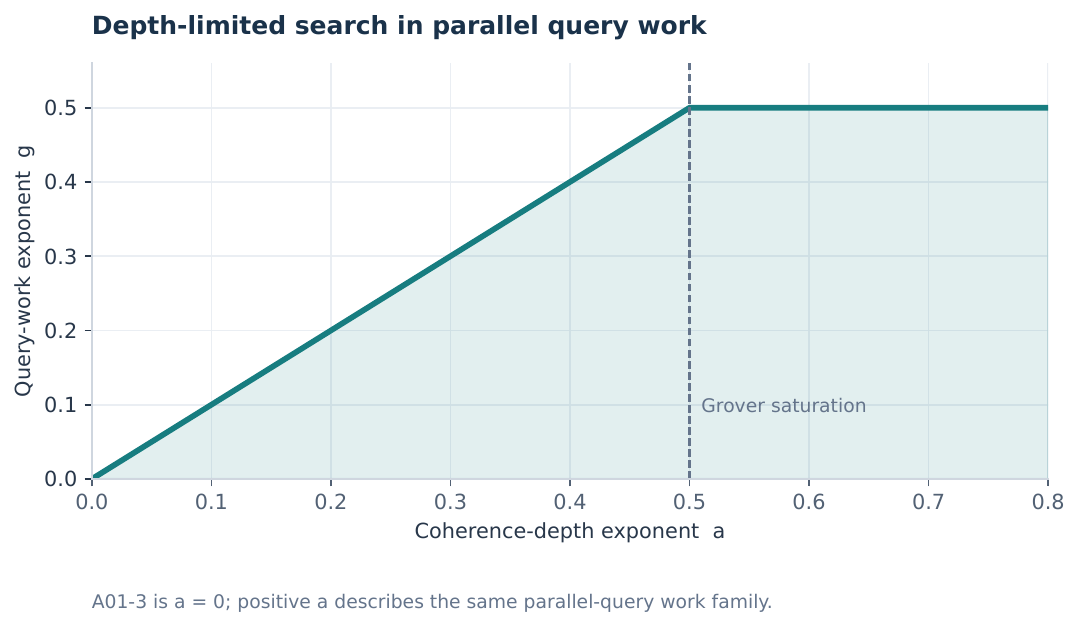}
  \end{minipage}
  \caption{Relative speedup exponent $g$ in the query model. (a) Four separations with matched classical and quantum query bounds. (b) Dependence on coherent query depth $D=N^a$ for unstructured search, measured in total parallel-query work.}
  \label{fig:results-degree}
\end{figure*}

When an advantage is established, the exponent $g$ of \eqref{eq:advantage-exponent} expresses its size as the fraction of the classical cost exponent that the quantum algorithm saves. Fig.~\ref{fig:results-degree}(a) applies it to four established query separations. Grover search saves half of the exponent ($g=1/2$, a quadratic speedup), element distinctness a third, NAND-tree evaluation about a third, and minimum spanning tree with coherent adjacency queries a quarter. All four values are measured in the same resource, oracle queries, so they can be compared with each other but not with end-to-end costs.

Fig.~\ref{fig:results-degree}(b) shows how a single resource limit changes the size of an advantage. In depth-limited unstructured search (A01-3), the quantum procedure may run coherent query sequences of depth at most $D=N^a$. The quantum saving then grows with the allowed depth, $g=a$, until it reaches the full Grover advantage at $a=1/2$. With constant depth, the total query work of quantum and classical search differs only by a constant factor, which is the level-(ii) negative recorded for A01-3; an end-to-end ceiling would also require the cost of implementing the oracle. The rest of the curve describes the same family as the depth budget grows. Appendix~\ref{app:parameter-regions} gives the derivation.

Table~\ref{tab:representative-cases} collects representative decisions and the cost or evidence that controls each. Across the register, the same three situations recur: matched bounds certify query separations, unavoidable interface costs impose ceilings on end-to-end speedups, and missing lower bounds leave comparisons open. The supplement gives the full record and sources of every case.

\begin{table*}[t]
\centering
\caption{Decisions produced by the assessment procedure: the contract, supported conclusion, and controlling cost or evidence.}
\label{tab:representative-cases}
\small
\renewcommand{\arraystretch}{1.12}
\begin{tabularx}{\textwidth}{@{}>{\raggedright\arraybackslash}p{.13\textwidth}>{\raggedright\arraybackslash}X>{\raggedright\arraybackslash}X>{\raggedright\arraybackslash}X@{}}
\toprule
Case & Contract and evidence & Supported conclusion & Controlling cost or evidence \\
\midrule
A01-1 & Coherent unstructured-search oracle & Established query advantage & Matched classical and quantum query bounds certify the relative type. \\
A55-2 & Mean estimation through controller-issued classical reads & Bounded end-to-end speedup ceiling, level (ii) & Transferred randomized read floor and matching classical sampling work. \\
A60-1 / A60-2 & Coherent value queries / controller-readable explicit words & Established query type / bounded end-to-end ceiling & Input access selects the coherent-query or classical-read bounds supporting the conclusion. \\
A37-1 / A37-2 & Compact local Hamiltonian: scalar observable / full classical amplitudes & Named-hypothesis task / polylogarithmic full-output ceiling & Observable hardness premise / writing floor and classical propagation bound in the stated regime. \\
A66-1 & Balanced NAND tree with coherent leaf queries & Established relative query degree & The matched classical baseline fixes the degree associated with the quantum query bound. \\
A69-1 & Ideal Boson Sampling under its sampling-hardness premise & Named-hypothesis advantage & The named hardness premise determines the evidence-conditioned scope. \\
A81-1 & Poisson FEM scalar functional with quantum and classical upper guarantees & Indeterminate comparison & An aligned necessary classical-cost bound is required for a ratio certificate. \\
\bottomrule
\vspace{1pt}
\end{tabularx}
\vspace{2pt}
\parbox{0.96\textwidth}{\footnotesize Each conclusion uses the access, accuracy, parameter and resource assumptions of its case record. Paired rows identify the contract component selecting the supporting bound.}
\end{table*}

\subsection{Operationalization: Blind Reapplication of the Rules}
\label{subsec:results-prompt}

To examine whether the rules are specified precisely enough for a different assessor to reach the same decisions, the rules of Sections~\ref{sec:cost-model} and~\ref{sec:advantage-framework} were written as a fixed prompt for a language-model agent, following the stages of Fig.~\ref{fig:assessment-overview}. No model is trained: the question is not predictive accuracy but how far the written rules determine an assessment applied without access to the authors' decisions.

Each documented record, with its variants, is assessed in its own isolated session, with web search and web fetch as the only tools. The first record receives only the algorithm name and one defining source, so the agent retrieves the literature and fixes the contract itself; the variants are requested by their task, input and output. No session sees the audit's verdicts, comparators, costs or restrictions. All \LLMSessions{} sessions, including those of Section~\ref{subsec:results-zoo}, use one prompt version (\texttt{\LLMPromptSha}), frozen with the output schema, model configuration and inputs before the first session; the supplement and \studyarchive{} contain the procedure, the hashes and every output.

Applied to the \LLMAuditRecords{} audited records, the agent assigns the audit's verdict to \LLMAgree{} (Cohen's $\kappa=\LLMKappa$) and the same coarse class (favorable, negative, indeterminate or outside) to \LLMCoarseAgree{} ($\kappa=\LLMCoarseKappa$). On the scale of Landis and Koch, both values indicate substantial agreement beyond chance, the coarse class at the upper end of that band \cite{landis1977kappa}. Where both give the same favorable verdict, the speedup type agrees in \LLMTypeAgree{} of \LLMBothPositive{} records; where both give a negative, its level agrees in \LLMTierAgree{} of \LLMBothNegative{}. Each of the \LLMDisagreements{} disagreements was examined individually against its primary sources (Supplementary Section~6). They concentrate where the rules admit more than one admissible contract or reading: whether an advantage holds on the whole task or only in a parameter regime, whether the available bounds decide the comparison, and whether the source compares with classical computation for its own task. In most of them the agent's bounds agree with the audit's, and the difference lies in the contract, regime or verdict label chosen.

The agent's records are a second application of the procedure, blind to the original verdicts. They are not an independent human assessment, and agreement does not make a verdict correct: both assessments apply the same rules, so a reading shared by both would not appear as a disagreement. Before it was frozen, the prompt was refined in \LLMDevSessions{} development sessions on the \LLMDevAuditRows{} documented records and on \LLMDevZooEntries{} entries of an earlier version of the Zoo. The \LLMVarRecords{} controlled variants were not given as development inputs, although they are further contracts for the algorithms of those records. The agreement therefore measures how reproducibly the written rules yield the authors' assessments on the cases used to formulate them, not performance on unseen claims.

\begin{table}[!t]\centering\caption{Verdicts of the assessment prompt on the Quantum Algorithm Zoo and on the audited records, with the manual audit.}\label{tab:llm-verdicts}
\footnotesize\begin{tabular}{@{}lrrr@{}}\toprule
& Zoo & \multicolumn{2}{c}{Audited records}\\\cmidrule(l){3-4}
Verdict & prompt & audit & prompt\\\midrule
Established & 33 & 16 & 19\\
Best-known & 3 & 0 & 0\\
Conditional & 7 & 9 & 5\\
Named hypothesis & 20 & 14 & 16\\
No claimed advantage & 12 & 28 & 30\\
Indeterminate & 19 & 23 & 23\\
Outside & 2 & 10 & 7\\
\midrule Total & 96 & 100 & 100\\
\bottomrule\end{tabular}\end{table}

\subsection{Application to a Public Catalogue}
\label{subsec:results-zoo}

The audit corpus was selected by the authors. The Quantum Algorithm Zoo \cite{zoo} is a public catalogue compiled independently of this work, whose \LLMZooEntries{} entries each carry a nominal speedup label, such as polynomial or superpolynomial, and references to their sources. The frozen prompt assesses each entry through its headline algorithm, the one that carries the label.

\LLMZooFavourable{} entries receive a favorable verdict, \LLMZooEstablished{} of them established; \LLMZooNegative{} receive a negative verdict, \LLMZooIndeterminate{} are indeterminate and \LLMZooOutside{} lie outside comparison scope (Table~\ref{tab:llm-verdicts}). Most established entries are query separations that the catalogue labels polynomial (Supplementary Section~6), while most superpolynomial labels become advantages under named hypotheses, such as the classical hardness of factoring, or indeterminate comparisons that lack a classical lower bound. Two entries receive an end-to-end type relative to the best-known classical method, and none a task-wide one. The catalogue labels describe the speedup of a primitive in its native model; the census records the model, premise or missing bound under which each one holds.

For the \LLMZooOverlap{} entries whose headline algorithm is also an audited record, from the same source and for the same task, the census and the audit assign the same verdict in \LLMZooOverlapAgree{}. On a catalogue that the authors did not assemble, the census thus shows the pattern found in the audit. Three properties of this application should be kept apart. It covers a public catalogue, but not a representative sample of the literature. Its source is independent of the authors, but the headline algorithms of \LLMDevZooAlgUsed{} of its entries were assessed while the prompt was refined, as entries of an earlier version of the catalogue or as audited records, so it is not a validation on unused cases; the \LLMDevZooUnseen{} entries that played no part in development show that the frozen prompt yields complete records on new inputs, not that their verdicts are correct (Supplementary Section~6). And its verdicts are single automated assessments, which the prompt itself labels as pending human review.

\section{Discussion and Conclusions}
\label{sec:conclusions}

Across \AuditScientific{} algorithm--contract records in \AuditTaskFamilies{} task families, the clearest evidence of a growing advantage comes from matched bounds in a declared query model: \AuditEstablished{} established separations. Whether any of them survives as an end-to-end speedup depends on the cost of supplying the oracle, running the computation and returning the requested result, and on the classical cost of the same task. No audited record has a certified end-to-end type, because the sources and models examined supply no compatible pair of bounds that fixes the exponent $g$. The paired records show how much can nonetheless be decided.

\subsection*{What changes when the contract changes}

For element distinctness, changing input access changes which lower bound applies. In the coherent value-oracle model the quantum algorithm uses $\Theta(N^{2/3})$ queries and the classical query complexity is $\Theta(N)$. When the words are supplied in classical memory and the coprocessor learns their values only through controller reads, every admissible hybrid procedure incurs a linear expected read cost in the worst case. Classical hashing already solves the task in expected linear work. A faster quantum circuit between reads could reduce the cost of one implementation, but the read requirement would still bound the end-to-end speedup by $O(1)$. Providing coherent access would change the contract and would require its own construction and access account. This distinction determines whether improving a primitive could change the asymptotic verdict.

The Hamiltonian pair illustrates a different decision. A compact description of the dynamics can support a question about a scalar observable. Asking instead for all $N$ amplitudes in classical form introduces a writing cost even when the Hamiltonian and initial state have short descriptions. For the compact family considered in Section~\ref{subsec:results-contract-pairs}, the output floor and a classical propagation bound together limit the speedup to a polylogarithmic factor in the stated regime. Thus the intended use of the result matters: a task that needs only an observable and one that needs an explicit vector require separate assessments. The full-vector ceiling alone does not determine the cost of estimating the observable.

\subsection*{What the corpus can establish}

A ceiling, a speedup type and a finite-size improvement answer different questions. In the explicit-data example, $S_{\mathrm{E2E}}=O(1)$ excludes an unbounded gain as $N$ grows. It leaves open both the tight order of the ratio and whether the quantum implementation is faster at a particular size. Resolving the latter question would require quantitative costs, including the constants for a specified implementation. Conversely, an indeterminate comparison can arise even when both implementations have rigorous upper bounds. For the finite-element scalar functional in A81-1, the work of a classical solver that constructs the full grid supplies an upper bound for obtaining the scalar. A certificate of growing advantage also needs evidence of the cost necessary to obtain that scalar under the same accuracy and input assumptions. Counting all grid points as obligatory would answer a different output question.

The prompt study shows that the rules are explicit enough to be applied without the authors: a blind agent that retrieves its own sources reproduces most verdicts of the audit and, where it differs, states the contract and bound it used, so each disagreement can be checked against the source. The disagreements show where the rules leave most room for judgment: between task-wide and regime-restricted bounds, between a decisive and an undecided comparison, and at the boundary of the outside-comparison category.

\subsection*{Implications for quantum engineering}

The cost model and the diagnosis translate into design questions. Because both procedures are charged on the same machine and in the same units, a proposed implementation can be compared term by term with a classical route, not only through its primitive. The classical-access transfer gives an architectural requirement: when the input reaches the coprocessor only through controller reads, no improvement of the circuit between reads lowers the read floor, so a growing advantage for an explicit-data task requires a task with sublinear read complexity or a different access contract, such as data computed by a compact oracle or a memory whose construction is amortized over many tasks. The output floor plays the same role for readout and directs design toward observable, sample or decision outputs where the application permits them. In this corpus, an interface cost that both procedures pay, usually reading the input or writing the output, limits \AuditMechShared{} of the \AuditNegative{} negatives, and a quantum implementation overhead limits \AuditMechOverhead{}; access to the input and the form of the output decide more of these negatives than the quantum processing itself.

The diagnosis also states what an algorithmic advantage needs in order to carry over to a complete implementation, and so gives a specific basis for reassessment. For a query separation, the next evidence is an implementation account for the oracle and a classical comparison in the same resource. For a task-wide ceiling, a proposed improvement must address the input, output or parameter restriction that produced the bound. For a comparison between upper guarantees, the missing evidence is a lower bound of the appropriate scope. Recording these distinctions makes it possible to identify precisely which conclusions would change with a new algorithm, a stronger theorem or a different computational contract.

\subsection*{Limitations}

Some limitations cannot be removed by the assessment itself. The corpus is purposive, and \AuditNegProbes{} of the \AuditNegative{} negatives probe deliberately constructed variants or restricted regimes, so the proportion of negatives is not a failure rate of published algorithms; records that share a provenance group are not independent evidence. The audit is a single coding by the authors. The prompt study measures the reproducibility of the rules, not the correctness of either assessment: it is not an independent human assessment, and the prompt was refined on the documented records and on most Zoo entries. The Zoo census covers a catalogue rather than a representative sample of the literature. Every record concerns a single task, so the amortization of construction across tasks is not evaluated. The conclusions are asymptotic: they bound the growth of speedup ratios and determine a finite-size advantage only when constants are available. Finally, the end-to-end types remain open because no compatible bounds sufficient to fix them were identified in the sources and models examined; deciding them requires new bounds or implementation accounts, not a different assessment of the existing evidence.

\appendices

\section{Classical-Access Ceilings for Three Benchmark Tasks}
\label{app:transfer-applications}

The following applications unpack the level-(ii) universal assessments
A55-2, A60-2, and A66-2 in Sec.~\ref{subsec:results-negative-ceilings}.
The shared \emph{interface} stores the $N$ input items in ordinary classical memory. The controller reads them adaptively and may perform arbitrary computation, including quantum computation. Input-dependent information reaches the coprocessor through the operations issued after these reads.
Costs charge each classical read, in addition to other operations. All
three comparisons use worst-case-over-input expected work for randomized
procedures, with failure probability bounded by a fixed constant smaller
than $1/2$.

\emph{A55-2 (bounded mean estimation).} Given $x\in[0,1]^N$, the task is
to return $\widetilde\mu$ such that
$|\widetilde\mu-N^{-1}\sum_i x_i|\le\varepsilon$ with success probability
at least $2/3$. For $0<\varepsilon<\varepsilon_0$ in the audited regime,
the randomized query lower bound for additive mean estimation is
\begin{equation}
 \bar R_{1/3}(\mathrm{Mean}_{N,\varepsilon})
 =\Omega\!\left(\min\{N,\varepsilon^{-2}\}\right).
 \label{eq:appendix-mean-lb}
\end{equation}
The bound uses worst-case bounded arrays with their values supplied through the declared item queries. A classical comparator either reads all $N$
entries or averages $O(\varepsilon^{-2})$ uniformly sampled entries;
Hoeffding's inequality gives constant success probability. Its expected
work is $O(\min\{N,\varepsilon^{-2}\})$. By
Proposition~\ref{prop:classical-transfer}, every admissible hybrid procedure
must perform at least the number of reads in
\eqref{eq:appendix-mean-lb} on a worst-case input. Consequently,
\begin{equation}
 S_{\mathrm{E2E}}(\mathrm{A55\mbox{-}2})
 \le \frac{O(\min\{N,\varepsilon^{-2}\})}
 {\Omega(\min\{N,\varepsilon^{-2}\})}=O(1).
\end{equation}
Montanaro's A55-1 contract supplies a coherent sampler and charges its oracle operations \cite{montanaro2015mc}.

\emph{A60-2 (element distinctness).} Given $N$ word-sized values, decide
whether any pair is equal. Under the worst-case classical item-query
model, randomized bounded-error query complexity is $\Omega(N)$:
an adversary can hide the only collision among the input positions.
A classical word-RAM procedure reads the items and detects duplicates in
$O(N)$ expected work using hashing, under the stated word and hashing
assumptions. The transfer proposition therefore yields
\begin{equation}
 S_{\mathrm{E2E}}(\mathrm{A60\mbox{-}2})=O(1).
\end{equation}
A60-1 supplies a coherent oracle, supporting Ambainis's $O(N^{2/3})$ quantum query algorithm \cite{ambainis2007ed}.

\emph{A66-2 (balanced read-once NAND tree).} Here $N=2^h$ denotes the number
of leaves of a balanced Boolean NAND tree, each stored as a separate
classical item. The classical randomized query complexity for bounded
error, in the matching expected-query formulation of the audit, is
$\Theta(N^\alpha)$, where
\begin{equation}
 \alpha=\log_2\!\left(\frac{1+\sqrt{33}}{4}\right)
 \approx0.7537.
 \label{eq:appendix-nand-alpha}
\end{equation}
At fixed error below $1/2$, a constant-factor cutoff and success amplification transfer these powers between expected-query and capped-query budgets, with the statistic specified for each bound.
A matching classical evaluation procedure exists; the corresponding
lower bound is transferred to hybrid controller-issued reads
\cite{saks1986gametrees,santha1995readonce}.
Thus $S_{\mathrm{E2E}}=O(1)$ for A66-2. The coherent-oracle contract A66-1 supports a quantum $\Theta(\sqrt N)$
discrete-query algorithm \cite{audit_arxiv_1005_1601}. Farhi--Goldstone--Gutmann established the Hamiltonian-oracle time bound; Childs--Cleve--Jordan--Yonge-Mallo supplied a discrete-query conversion with $N^{o(1)}$ overhead \cite{farhi2008nand,childs2009nand}.

\emph{Scope of the reduction.} The classical simulator used to prove
Proposition~\ref{prop:classical-transfer} may expend exponentially many
arithmetic operations sampling quantum measurement distributions. The \emph{query} resource charges controller-issued input reads and permits arbitrary internal computation. This simulation therefore transfers the classical read lower bound to the hybrid procedure. The information-flow premise specifies the controller-mediated contract used in all three cases.

\section{Full Classical Outputs: Constructive Ceilings}
\label{app:full-output}

These three examples combine an obligatory classical output with an
admissible classical upper bound for \emph{the same instance family}. For compact inputs, $L_{\mathrm{in}}=0$ and the writing floor supplies $L_{\mathrm{out}}$. Combining it with the classical comparator gives the ratio bound of Proposition~\ref{prop:interface-ceiling}. The following arithmetic-model ceilings also give reference-machine logical-work ceilings under a finite-precision implementation with the stated error and at most polylogarithmic overhead.

\subsection{Sparse Hermitian Linear Systems (A04-3)}
\label{app:hhl-full-output}
The input comprises a Hermitian, invertible, explicitly supplied $s$-sparse matrix
$A\in\mathbb C^{N\times N}$ and a nonzero explicit vector $b$. The spectrum satisfies
\begin{equation}
 \operatorname{spec}(A)\subseteq[-1,-1/\kappa]\cup[1/\kappa,1].
\end{equation}
The task is to \emph{write} $\widetilde x\in\mathbb C^N$ with
$\|\widetilde x-A^{-1}b\|_2\le\eta\|A^{-1}b\|_2$.
With $B=A^2$ and $c=Ab$, the system $Bx=c$ has the same solution and
$\operatorname{spec}(B)\subseteq[\kappa^{-2},1]$. The degree-$j$
Chebyshev semi-iteration, initialized at zero, has the standard
polynomial error estimate \cite{audit_doi_10_1016_s0167_8191_01}
\begin{equation}
 \frac{\|x_j-x\|_2}{\|x\|_2}
 \le 2\left(\frac{\kappa-1}{\kappa+1}\right)^j
 \quad(\kappa>1).
 \label{eq:appendix-cheb-solve}
\end{equation}
Each application of $B$ is computed as $v\mapsto A(Av)$, without
storing the generally denser matrix $A^2$. Thus the comparator uses
$O(sN\kappa\log(2/\eta))$ arithmetic operations; for $\kappa=1$,
$x=Ab$ directly. Since the requested dense output requires
$\Omega(N)$ word writes, the output floor is $L_{\mathrm{out}}=\Omega(N)$. Proposition~\ref{prop:interface-ceiling}
implies
\begin{equation}
 S_{\mathrm{E2E}}=O\!\left(s\kappa\log(2/\eta)\right).
 \label{eq:appendix-hhl-ceiling}
\end{equation}
This is a constant ceiling for fixed $s,\kappa,\eta$ and a
polylogarithmic ceiling when the indicated factors are polylogarithmic
in $N$, subject to the declared arithmetic-precision model. The HHL primitive supplies a normalized quantum state. A complete classical-output route includes its reconstruction, norm and phase processing; the task-wide ceiling above follows directly from the writing obligation.

\subsection{Compact Local Hamiltonians (A37-2)}
\label{app:hamiltonian-full-output}
In dimension $N=2^n$, the Hamiltonian is $H=\sum_{\ell=1}^L H_\ell$, with $k$ fixed,
$k$-local terms $\|H_\ell\|\le1$, and a compact classical list of the
terms. Given the initial state $|0^n\rangle$, time $T$, and
$0<\eta\le\eta_0<1$, the task is to output the $N$ amplitudes of
$e^{-iHT}|0^n\rangle$ with $\ell_2$ error at most $\eta$ up to a
global phase. For any normalization $\Lambda\ge\|H\|$, the scaled variables are $Y=H/\Lambda$ and $\tau=\Lambda T$. The choice $\Lambda=L$ suffices. The Chebyshev--Bessel expansion is \cite{audit_doi_10_1063_1_448136,audit_doi_10_1016_j_matcom_2021_12_002}
\begin{equation}
 e^{-iHT}=J_0(\tau)I+2\sum_{j\ge1}(-i)^jJ_j(\tau)T_j(Y).
 \label{eq:appendix-bessel}
\end{equation}
Because $\|T_j(Y)\|\le1$ and
$|J_j(\tau)|\le(e|\tau|/(2j))^j$, truncation after
$K=O(\Lambda T+\log(1/\eta))$ terms achieves the desired operator
error. Each multiplication $H v$ applies $L$ local matrices to the
state vector in $O(NL2^k)$ arithmetic operations, yielding
\begin{equation}
 U_C=O\!\left(NL2^k[\Lambda T+\log(1/\eta)]\right).
 \label{eq:appendix-hamiltonian-comparator}
\end{equation}
A writing witness in the same compact family has
$H=\sum_{j=1}^nX_j$ and $T=\pi/4$. The final state is
\begin{equation}
 |\psi(T)\rangle=\bigotimes_{j=1}^n
 \frac{|0\rangle-i|1\rangle}{\sqrt2};\qquad
 |\langle z|\psi(T)\rangle|^2=\frac1N.
\end{equation}
If a putative sparse explicit output has $r$ nonzero entries, then
\begin{equation}
 \min_{\theta}\|\widetilde\psi-e^{i\theta}\psi(T)\|_2^2
 \ge 1-\frac rN.
 \label{eq:appendix-hamiltonian-support}
\end{equation}
Hence $r\ge(1-\eta^2)N$ and every admissible procedure has a
worst-case $\Omega(N)$ output obligation, even with explicit sparse
storage. Combining this with \eqref{eq:appendix-hamiltonian-comparator}
produces, using $L_{\mathrm{out}}$ alone in Proposition~\ref{prop:interface-ceiling},
\begin{equation}
 S_{\mathrm{E2E}}
 =O\!\left(\frac{L2^k[\Lambda T+\log(1/\eta)]}{1-\eta^2}\right).
 \label{eq:appendix-hamiltonian-ceiling}
\end{equation}
For $k$ fixed, $L,T,\log(1/\eta)=\operatorname{polylog}N$, and
$\eta\le\eta_0<1$, this is a polylogarithmic ceiling in $N$, level~(iii). This \emph{worst-case task ceiling} follows from the explicit-support witness and the classical propagation bound over the declared compact family.

\subsection{Diffusion on a Cycle (A79-3, Subfamily P79)}
\label{app:ode-full-output}
For $N\ge4$, the periodic conductances are given by
\begin{equation}
 a_{i+\frac12}=1+\frac12\sin(14\pi i/N+0.3),
 \qquad \frac12\le a_{i+\frac12}\le\frac32,
\end{equation}
where indices are interpreted modulo $N$. The matrix $A$ has off-diagonal
entries $A_{i,i\pm1}=a_{i\pm1/2}$ and diagonal
$A_{ii}=-a_{i-1/2}-a_{i+1/2}$. This is the symmetric three-point
diffusion generator on the cycle. The initial data and solution are
\begin{equation}
 (x_0)_i=1+\tfrac14\sin(2\pi i/N),\qquad
 x(T)=e^{AT}x_0.
\end{equation}
The task is to write $N$ real entries with
$\|\widetilde x(T)-x(T)\|_\infty\le\eta$ for $\eta<3/4$.
The matrix $A$ has row sums zero, nonnegative off-diagonal entries,
and total exit rate at most three. Consequently
$P=I+A/3$ is a nonnegative row-stochastic matrix, and
\begin{equation}
 e^{AT}x_0=e^{-3T}\sum_{j=0}^{\infty}
 \frac{(3T)^j}{j!}P^jx_0.
 \label{eq:appendix-uniformization}
\end{equation}
The error after $K$ terms obeys
\begin{equation}
 \|x(T)-x_K(T)\|_\infty
 \le \|x_0\|_\infty\,
 \Pr\{\operatorname{Pois}(3T)>K\}.
\end{equation}
A Poisson tail bound permits
$K=O(T+\log(\|x_0\|_\infty/\eta))$; each $P v$
requires $O(N)$ operations plus evaluation of the coefficient formula.
For per-coefficient evaluation cost $c_A$ this gives
\begin{equation}
 U_C=O\!\left(N[c_A+T+\log(1/\eta)]\right).
 \label{eq:appendix-ode-comparator}
\end{equation}
Moreover, the semigroup is stochastic, so the componentwise bounds
$3/4\le x_i(T)\le5/4$ hold for all $T\ge0$. Thus any explicit
$\eta$-accurate output for $\eta<3/4$ contains $N$ nonzero
components. Taking $L_{\mathrm{in}}=0$ and the task-wide $L_{\mathrm{out}}=\Omega(N)$ in Proposition~\ref{prop:interface-ceiling},
\eqref{eq:appendix-ode-comparator} imply
\begin{equation}
 S_{\mathrm{E2E}}=O\!\left(c_A+T+\log(1/\eta)\right).
 \label{eq:appendix-ode-ceiling}
\end{equation}
For fixed parameters this is a level-(ii) subregime; for
polylogarithmically bounded parameters it certifies the primary
level-(iii) assessment of P79. Since the mean of $x_0$ is one,
$\|x(T)\|_2\ge\sqrt N$ and
$\sup_{0\le t\le T}\|x(t)\|_2\le(5/4)\sqrt N$;
therefore the trajectory also satisfies a uniform relative-norm bound.
These bounds specify the diffusion subfamily P79; Berry's sectorial ODE algorithm has the generator conditions stated in its source \cite{berry2014ode}.

\section{Depth-Limited Queries and Resource Scope}
\label{app:parameter-regions}

\emph{Depth-limited search (A01-3).} In the explicitly stated
parallel-query model, the coherent query depth is $D=N^a$ with
$0\le a\le1/2$. A truncated-amplitude-amplification strategy uses
$\Theta(N/D^2)$ independent processors, each making $\Theta(D)$
queries, for total work $\Theta(N/D)$. Against the $\Theta(N)$
classical unstructured-search baseline, its \emph{query-work}
speedup is $\Theta(D)$ and
\begin{equation}
 g(a)=\frac{\log D}{\log N}=a,
 \quad 0\le a\le\tfrac12,
 \label{eq:appendix-depth-region}
\end{equation}
with saturation at $g=1/2$ beyond the Grover depth scale. The registered A01-3 negative is the fixed-depth point $a=0$; positive $a$ values describe the depth dependence of the same parallel-query work family.

\emph{Finite-element scalar functional (A81-1).} Restrict to the Poisson subfamily P81 on $[0,1]^d$, homogeneous Dirichlet data, fixed $d$, and bounded source and test functions with the regularity needed for $O(h^2)$ error in the scalar functional. The target is $L(u)=\int m(x)u(x)\,dx$ to error $\varepsilon$, with $h=\Theta(\sqrt\varepsilon)$. The available \emph{upper bounds} are
\begin{equation}
\begin{aligned}
 U_{\mathrm{MG}}&=\widetilde O(\varepsilon^{-d/2}),\\
 U_{\mathrm{WoS}}&=\widetilde O(\varepsilon^{-2}),\\
 U_{\mathrm{BPX}}&=\widetilde O(\varepsilon^{-1}).
\end{aligned}
\label{eq:appendix-fem-routes}
\end{equation}
The multigrid upper bound counts full-grid work. The WoS upper guarantee uses a bounded-second-moment source-term estimator with controlled boundary bias and a sufficient sample budget. Type certification requires a matched necessary-cost bound for the aligned scalar task or the compared classical implementations.

The BPX upper guarantee uses Theorem 6.5 and Appendix A of Deiml--Peterseim, including the preparers $U_r,U_m$, coefficient oracle $U_A$, normalization factors, regularity and fixed dimension \cite{deimlPeterseim2024}. Its discretized-functional tolerance and the energy regularity convention of Remark 6.7 are specified alongside the $O(h^2)$ functional-discretization assumption used here. The dimension dependence follows Remark 6.6.

The protocol assigns A81-1 an Indeterminate verdict and records the necessary classical-cost bound as the requirement for a speedup-ratio certificate. The compared WoS contract is the stated Poisson/source-term problem \cite{montanaroPallister2016,deimlPeterseim2024}.

\emph{Query versus end-to-end degrees (A76-1/A78-1).}
Bernstein--Vazirani has one quantum query versus $\Theta(n)$ classical queries, but explicitly reporting its secret uses $n$ bits. Jordan's affine finite-precision witness similarly has one coherent value query; for general near-linear functions, the source promises and amplification for joint success matter \cite{bernstein1997complexity,jordan2005gradient,gilyen2019gradient}. The supplement specifies the query-model certificates through complete witnesses and a finite-return classical bound.

The elementary shared-cost ceiling is conditional. Its hypotheses are that the output has $r$ explicitly reported components, one implemented quantum oracle use costs at least $h(r)\ge1$, and an admissible classical procedure uses $O(r)$ evaluations costing at most $O(h(r))$ each, with remaining work at most $\widetilde O(r)$. Then
\begin{equation}
 C_C\le\widetilde O(rh+r),\qquad
 C_Q\ge\widetilde\Omega(\max\{h,r\}).
\end{equation}
Since $rh\le\max\{h,r\}^2$, $C_C\le\widetilde O(C_Q^2)$ and any defined relative end-to-end exponent satisfies $g_{\mathrm{E2E}}\le1/2$, provided the suppressed output-word factors are subpolynomial in the compared cost. This ceiling uses shared evaluation costs, explicit component output and instance information supplied through the declared oracle. These are the contract conditions for the argument. Both records have an indeterminate E2E type and the corresponding query-model certificate.

\section{Proofs for the Cost Scaling Analysis}
\label{app:cost-scaling-proofs}

\begin{proof}[Proof of Proposition~\ref{prop:explicit-data}]
The coprocessor receives only operations issued by the controller, so a run depends on the instance only through the memory locations it reads. For each fixed $i$, the runs on $x$ and $x^{(i)}$ are coupled through the same random bits and, while they have issued the same operations, the same measurement outcomes. The runs then coincide until location $i$ is read. If $p_i$ is the probability that the run on $x$ never reads $i$, then on that event both runs return the same output, which is wrong for at least one of them; the two failure probabilities thus sum to at least $p_i$, so $p_i\le 2\delta$. Summing $1-p_i\ge 1-2\delta$ over $i$ gives the bound.
\end{proof}

\begin{proof}[Proof of Proposition~\ref{prop:classical-transfer}]
A run of any hybrid procedure $\mathcal P$ is a sequence of controller steps. Each step either
reads a memory location, issues a coprocessor operation whose description depends only on the values
read so far and on earlier measurement outcomes, or receives a measurement outcome. The outcome
distribution of a measurement is determined by the sequence of operations issued before it. So, given
the values read so far, the outcome distribution is a fixed function of those values and does not
depend on unread items. A classical randomized simulator $\mathcal A$ queries $x_i$
whenever $\mathcal P$ reads location $i$. Between queries, $\mathcal A$ samples each measurement
outcome from this conditional distribution, which it can compute with unbounded internal
computation. Then $\mathcal A$ and $\mathcal P$ produce identically distributed transcripts and
outputs on every instance, with the same number of queries as reads. Hence $\mathcal A$ succeeds with
probability at least $1-\delta$, its worst-case and expected query counts equal the corresponding
read counts of $\mathcal P$, and these are at least $R_\delta(f)$ and $\bar R_\delta(f)$, respectively.
Query complexity does not charge internal computation, so the exponential cost of simulating the
coprocessor is irrelevant.
\end{proof}

\begin{proposition}[Gate set and topology]
\label{prop:gate-set-topology}
In the regime $C_C^{\mathrm{E2E}}\to\infty$, the admissible class consists of equivalent implementations with width $q=\mathrm{polylog}(C_C^{\mathrm{E2E}})$, at most $(C_C^{\mathrm{E2E}})^{O(1)}$ gates, and an inverse-polynomial total simulation-error budget. Two fixed finite approximately universal gate sets, closed under inverses and equipped with effective synthesis procedures, simulate each other with polylogarithmic overhead. The minimum logical costs within this admissible class therefore differ by at most a polylogarithmic factor. Restricting connectivity to a line or square grid has the same property. Any defined relative exponent $g$, or its declared limsup, is unchanged. This concerns logical work, not physical elapsed time.
\end{proposition}

\begin{proof}
For $G$ gates and total error budget $\eta$, synthesize each gate to error $O(\eta/G)$. The telescoping norm bound controls accumulated error, while Solovay--Kitaev synthesis uses $\mathrm{polylog}(G/\eta)=\mathrm{polylog}(C_C^{\mathrm{E2E}})$ operations per gate \cite{dawson2006solovay}. Simulating minimum-cost admissible implementations in each direction gives the two-sided cost comparison; this does not claim that arbitrary optimizing compilers preserve the length of a redundant circuit. On a line, bring the two operands together along a path and restore them with $O(q)$ adjacent swaps; on a square grid this takes $O(\sqrt q)$. Each swap is a constant-size logical operation before synthesis. Conversely, unrestricted connectivity can execute a restricted circuit directly. Thus the logarithm of the cost-change factor is $o(\log C_C^{\mathrm{E2E}})$, which leaves the relative exponent unchanged.
\end{proof}

For a subpolynomial advantage ($g=0$), a polylogarithmic overhead can change the growth class of the ratio. Conversely, when the circuit width grows polynomially with the problem, as in the memories and encodings discussed in Sec.~\ref{subsec:computational-models-workflows}, the routing factor can be polynomial, and the topology must be declared; search over spatial regions is an example \cite{aaronson2005spatial}.

\section*{Data and Code Availability}
\ifarXiv
The assessment prompt, its output schema, the scripts that run and analyze it, the audit workbook with the script that regenerates the tables, figures and counts of this article, and the inputs, outputs and analysis of the prompt study are openly available on Zenodo at \url{https://doi.org/10.5281/zenodo.25330082} \cite{promptrepo}, under CC BY 4.0 (prompt, schema, workbook and results) and the MIT License (code). The supplementary material is available as an ancillary file of this arXiv record.
\else
The assessment prompt, its output schema, the scripts that run and analyze it, the audit workbook, and the inputs, outputs and analysis of the prompt study are openly available on Zenodo at \url{https://doi.org/10.5281/zenodo.25330082} \cite{promptrepo}, under CC BY 4.0 (prompt, schema, workbook and results) and the MIT License (code). The audit workbook, the script that regenerates the tables, figures and counts from it, and the sources of the article are also supplied in the accompanying reproducibility archive.
\fi

\section*{Acknowledgment}
Generative AI (Claude, Anthropic) was used to translate text from Spanish into English, to improve the narrative wording of the manuscript, and to generate the scripts that run the proposed assessment prompt.
\bibliographystyle{IEEEtran}
\bibliography{references}
\ifTQEtemplate\EOD\fi
\end{document}